\documentclass[letterpaper,12pt]{article}

\usepackage[utf8]{inputenc}
\usepackage{geometry,setspace}
\def\spacingset#1{\renewcommand{\baselinestretch}%
	{#1}\small\normalsize} \spacingset{1}
\spacingset{1.35}

\usepackage{pdfpages}
\usepackage[title]{appendix}
\usepackage{soul}
\usepackage{blkarray}
\usepackage{amsmath}
\usepackage{booktabs,caption,widetable,threeparttable}
\usepackage{tikz,fullpage}
\usetikzlibrary{arrows,	petri, topaths}
\usepackage{rotating,graphicx,lscape,pgf,float,color}
\usepackage[position=top]{subfig}
\usepackage{nicematrix}

\usepackage[authoryear]{natbib}
\usepackage{bibentry}
\usepackage{url}
\usepackage[colorlinks = true, allcolors = blue]{hyperref}
\usepackage[inline]{enumitem}
\usepackage{listings}
\usepackage[reftex]{theoremref}
\usepackage{amsmath, amsthm, amssymb, bm, mathtools, amsfonts, subdepth}
\mathtoolsset{showonlyrefs}

\theoremstyle{definition}
\newtheorem{example}{Example}

\theoremstyle{plain}
\newtheorem{thm}{Theorem}
\newtheorem{corol}{Corollary}
\newtheorem{ass}{Assumption}
\newtheorem{lemma}{Lemma}
\newtheorem{prop}{Proposition}

\DeclarePairedDelimiter{\abs}{\lvert}{\rvert}
\DeclarePairedDelimiter{\norm}{\lVert}{\rVert}
\newcommand{\bnu}{\boldsymbol{\nu}}
\newcommand{\w}{\omega}

\newcommand{\btau}{\boldsymbol{\tau}}

\newcommand{\E}{\mathbb{E}}

\DeclareMathOperator{\tr}{tr}
\DeclareMathOperator{\Cov}{Cov}
\newcommand{\cT}{\mathcal T}
\DeclareMathOperator{\Var}{Var}
\DeclareMathOperator{\eff}{eff.rank}

\title{Variance estimation with multi-way clustering and many regressors\thanks{
We are grateful to  Isaiah Andrews, Mikkel Solvsten and Valentin Verdier for discussions. The Online Appendix is available \href{https://www.dropbox.com/scl/fi/twffxpknlomlms08vsiw5/online_appendix.pdf?rlkey=rqwxqtyzb9bitv1swsa94n0ah&dl=0}{here}.
}} 

\author{
         \textsc{Baiyun Jing}%
    \thanks{Department of Economics, Harvard University, Littauer Center, Cambridge, MA, 02138, United States. E-mail: bjing@fas.harvard.edu},\
    \textsc{Anna Mikusheva}%
    \thanks{
        Department of Economics, M.I.T.,  and Aarhus Center for Econometrics, 50 Memorial Drive, E52-526, Cambridge, MA, 02142, United States. E-mail: amikushe@mit.edu.; corresponding author
      }
   }

\date{ December 16, 2026 }

\begin{document}

\maketitle

\begin{abstract}
We propose a variance estimator for linear regressions with many controls and general multi-way clustered dependence. The estimator is unbiased for arbitrary sets of controls and cluster structures and remains applicable in highly unbalanced panels. Our approach builds on Rao's minimum norm quadratic unbiased estimation (MINQUE). We derive an explicit characterization of the MINQUE solution, show that it can be computed efficiently without inverting prohibitively large matrices, and provide sufficient conditions for consistency. For regressions with two-way fixed effects, we obtain primitive consistency conditions under independent errors, one-way clustering, and two-way clustering, expressed in terms of the local connectivity of the observed panel. In simulations calibrated to an experiment with radiologists, MINQUE delivers accurate inference even in sparse, unbalanced panels, while existing variance estimators can substantially understate uncertainty. An empirical application to a cluster-randomized trial illustrates that the resulting standard errors can materially affect statistical significance.

    \bigskip
    
     
     \bigskip
     
\end{abstract}

\section{Introduction}

Applied work often estimates causal effects from data with complicated dependence. The same individual may belong to different groups, be observed at different times, or interact repeatedly with different entities. Much of this dependence is absorbed by fixed effects, leading to regressions with many controls. Researchers often believe that some dependence remains and therefore cluster along one or several dimensions. They partition observations into clusters, assuming that errors may be arbitrarily correlated within a cluster, while observations that do not belong to any common cluster  have uncorrelated errors. For example, a study of an educational program may include teacher and student fixed effects and still cluster by classroom and student. See \cite{cameron2026inference} for a recent survey.

There is no existing variance estimator that is reliable in all such settings. As \cite{mackinnon2026can} puts it, ``Some methods typically perform much better than others, but no method yields reliable inferences in every case.'' Several recent estimators work under one-way clustering with many controls, but none is known to work under two-way clustering in unbalanced panels with many controls. The difficulty is that, with many controls, residuals differ from the errors not only in scale but also in their dependence structure. In unbalanced panels with heteroskedasticity, leverage also varies substantially across observations, so this cannot be repaired by a simple degrees-of-freedom adjustment \citep{imbens2016robust}.

We study the minimum norm quadratic unbiased estimator (MINQUE) of \cite{rao1970estimation, rao1971estimation}. Among quadratic forms in the residuals that are unbiased for the variance, MINQUE chooses the one with the smallest norm. Rao characterized it through a linear system \citep[see also][]{pukelsheim1976estimating}. The estimator is unbiased for any set of controls and any  dependence structure, including multi-way fixed effects with multi-way clustering. We make three main contributions.

First, we show that for the variance of a linear contrast of OLS the target always lies in the range of Rao's system, so MINQUE exists and is unique for \textit{every} design and \textit{every} dependence structure. This is important because the system is singular whenever fixed effects are at the cluster level. \cite{kolesar2026cluster} characterize MINQUE under one-way clustering through the inverse of a Khatri-Rao product (their Lemma~2.1), and do not pursue it because ``computing the estimator [\ldots] is not feasible in large datasets or in datasets with large clusters'' and ``general sufficient conditions for the invertibility of the Khatri-Rao product are, to our knowledge, unknown.'' With cluster-level fixed effects this product is singular, yet MINQUE exists. We also show how to compute it by conjugate gradients without forming the system matrix (Section~\ref{subsec:computation}).

Second, we prove consistency of MINQUE for general dependence structures and arbitrary sets of controls. A sufficient condition is a lower bound on the smallest eigenvalue of a leverage-type operator \textit{restricted to the relevant subspace}. This restriction matters because the full operator is often singular when fixed effects are present, while the restricted eigenvalue may still be bounded away from zero. The same bound also controls the convergence rate of the conjugate gradient algorithm.

Third, for two-way fixed effects in an unbalanced panel we give primitive conditions under independent errors, one-way clustering, and two-way clustering. They require a minimal degree of balance in the subpanel observed around each observation. To our knowledge, MINQUE is the only estimator shown to be consistent with two-way fixed effects and two-way clustering in unbalanced panels. Simulations calibrated to \cite{agarwal2023combining} suggest that our required local connectivity conditions are conservative. MINQUE performs well even when they fail, including in designs where existing two-way estimators are unreliable. As a separate technical contribution, we prove a central limit theorem for OLS with many controls under two-way clustering without exchangeability, where Gaussian limits are not automatic \citep{menzel2021bootstrap}.

\paragraph{Relation to the literature.} Under independent errors, MINQUE is the estimator of \cite{rao1970estimation}, which coincides with those of \cite{bera2002some} and \cite{cattaneo2018inference}, and the latter establish its validity with many regressors. What we add in this case is a primitive design condition (Theorem~\ref{thm: independent}) and a computational method. Leave-one-out alternatives include \cite{kline2020leave} and \cite{jochmans2022heteroscedasticity}. Under one-way clustering with many regressors, consistent estimators include \cite{kolesar2026cluster} and \cite{anatolyev2026many}. The closest to our approach is \cite{d2018cluster}. In this setting we make MINQUE available by proposing how to calculate it and providing a low level conditions for consistency. For two-way clustering, the estimators of \cite{cameron2011robust} and \cite{davezies2025analytic} assume a fixed number of controls and may fail when that number is large, while the resampling procedures of \cite{mackinnon2021wild, mackinnon2023fast, mackinnon2024jackknife} are also justified mainly in the framework with a fixed number of regressors. We recently became aware of independent work by \cite{chen2026projection}, which also builds on Rao's minimum norm principle and is written in the language of linear functionals. It requires restrictions on the size of the clusters for consistency and imposes high-level conditions on the linear system that defines the estimator. We do not rely on such restrictions, and for regressions with two-way fixed effects, derive primitive conditions for consistency in terms of the local connectivity of the panel.

Section~\ref{sec:unbiased} defines MINQUE and its computation, Section~\ref{sec: consistency}
proves consistency, Section~\ref{sec: indep and one-way} adapts results to independent errors and one-way clustering,
Section~\ref{sec: two-way clustering} examines two-way clustering,
Section~\ref{sec:calibrated} provides simulation results, and Section~\ref{sec:empirical} applies the
estimator to the regressions of \cite{sorrenti2025causal}.

\section{Unbiased variance estimation}
\label{sec:unbiased}

\subsection{Setup}
We consider the standard linear regression model with strict exogeneity
\begin{align}\label{eq: OLS regression}
    Y_\ell = \beta' X_\ell+\delta'W_\ell + e_\ell,
\qquad
\mathbb{E}[e_\ell\mid X,W]=0,
\end{align}
where $X_\ell$ is a scalar regressor of interest, $W_\ell$ is a potentially
high-dimensional vector of control variables, and $n$ observations are
available. Our object of interest is the scalar coefficient $\beta$.
Throughout, all results are understood to be conditional on $X$ and $W$.
The main challenge for inference is the potentially complex dependence structure across observations. Let \(\mathcal T\) be a symmetric set of pairs of observation indices such that
\[
\mathbb{E}[e_\ell e_{\tilde\ell}]=0
\qquad\text{whenever   }(\ell,\tilde\ell)\notin\mathcal T.
\]
Thus, \(\mathcal T\) records the pairs of observations whose errors may be correlated.

\begin{example}\label{ex: independent}
If all observations are uncorrelated then $\mathcal{T}=\{(\ell,\ell), \ell=1,...,n\}$.
\end{example}
\begin{example}\label{ex: one-way clustering}
Suppose the data form an unbalanced panel, with observation index
\(\ell=(i,t)\), where \(i\in\{1,\ldots,N\}\) and
\(t\in\{1,\ldots,T\}\). Let \(\mathcal O\) denote the set of observed
unit--time pairs. Under one-way clustering by unit, errors may be
correlated only across observations belonging to the same unit. Hence,
\begin{align*}\label{eq: set T for one way}
    \mathcal{T}=\left\{((it),(is)), \forall i, t,s \mbox{  such that }(it), (is)\in\mathcal{O}\right\}.
\end{align*}
\end{example}

\begin{example}
In the setting of Example \ref{ex: one-way clustering}, two-way clustering
allows errors to be correlated when two observations share either a unit
or a time period. In this case,
\begin{align*}
    \mathcal{T}= \left\{ ((it),(jt)), \forall i,j, t :(it), (jt)\in\mathcal{O} \right\} \bigcup \left\{ ((it),(is)), \forall i, t,s :(it), (is)\in \mathcal{O} \right\}.
\end{align*}
\end{example}
Define $M=I_n-W(W'W)^{-1}W'$ as the residual-maker that projects out the controls. Under strict
exogeneity, the OLS estimator
$\hat\beta_{\mathrm{OLS}}
=
(X'MX)^{-1}X'MY
=
\sum_{\ell=1}^n\omega_\ell Y_\ell$
is unbiased for $\beta$, where the weights
$\omega_\ell=(X'MX)^{-1}(X'M)_\ell$
are fixed and known. Moreover, the weight vector
$\omega$ satisfies $M\omega=\omega$. Under suitable regularity conditions,
$\hat\beta_{\mathrm{OLS}}$ is also consistent and asymptotically normal. Its variance is
\[
V
=
\operatorname{Var}\left(\sum_{\ell=1}^n\omega_\ell e_\ell
\right)
=
\sum_{(\ell,\tilde\ell)\in\mathcal T}
\omega_\ell\omega_{\tilde\ell}
\mathbb{E}[e_\ell e_{\tilde\ell}].
\]

Our goal is to construct an unbiased estimator $\hat V$ of $V$ and, under
suitable technical conditions, establish ratio consistency,
$\frac{\hat V}{V}\xrightarrow{p}1.$
Such an estimator can then be used to construct valid confidence sets for
$\beta$. We construct an unbiased estimator under the true null hypothesis
$H_0:\beta=\beta_0$. Under this hypothesis, we can use the observable
residual
$$\hat e=M(Y-\beta_0X)=M(W\delta+e)=Me.$$
In applications, $Y-\hat\beta_{\text{OLS}} X$ can
replace $Y-\beta_0X$ (see Lemma~\href{https://www.dropbox.com/scl/fi/twffxpknlomlms08vsiw5/online_appendix.pdf?rlkey=rqwxqtyzb9bitv1swsa94n0ah&dl=0}{OA.1} in the Online Appendix).

\paragraph{Why do plug-in estimators fail?} A naive plug-in estimator replaces the unobserved errors with OLS residuals,
$$
\hat{V}_{naive}=\sum_{(\ell, \tilde{\ell}) \in \mathcal{T}}  \omega_\ell \omega_{\tilde{\ell}} \cdot \hat e_\ell \hat e_{\tilde{\ell}}.
$$
In general, this estimator is biased and  inconsistent when the number of regressors is proportional to the sample size. The issue is that, when the regression includes many controls, the residuals \(\hat e\) can differ substantially from the underlying errors \(e\). Put differently, OLS partially overfits the noise, so residuals have less variation than the corresponding errors. This phenomenon is already apparent under independent errors. On average, the squared residuals tend to understate the error variances. The familiar degrees-of-freedom adjustment corrects this bias under homoskedasticity, but it does not generally provide a consistent variance estimator under arbitrary heteroskedasticity. In the latter case, the amount of shrinkage varies across observations and depends on the leverage structure of $W$. The problem becomes even more complicated when the errors are dependent, since the residuals  have a substantially different dependence structure from the errors.

\paragraph{MINQUE estimator.} The estimator we propose is defined as a quadratic form $\hat V=\hat e'\Omega \hat e$, where the $n\times n$  matrix $\Omega$ is a solution to the following optimization problem
\begin{align}\label{eq:defining-estimator}
    \Omega=\arg\min_\Omega \quad & \| \Omega \|_F^2 \\ 
\text{subject to}  \text{    (A): }\quad & M \Omega  M = \Omega, \\  \text{(B): }\quad
&  \Omega_{\ell \tilde{\ell}} = \omega_\ell \omega_{\tilde{\ell}} \quad \text{for all } (\ell, \tilde{\ell}) \in \mathcal{T}.
\end{align}
Here $\|\Omega\|_F^2=\tr(\Omega'\Omega)$ is the Frobenius norm. The restrictions (A) and (B) guarantee that $\hat V$ is unbiased estimator. Indeed,
\[
\mathbb{E}[\hat{V}] = \mathbb{E}[\hat e' \Omega \hat e] \underset{(A)}{=} \mathbb{E}[e' \Omega e] = \sum_{(\ell, \tilde{\ell}) \in \mathcal{T}} \Omega_{\ell \tilde{\ell}} \mathbb{E}[e_\ell e_{\tilde{\ell}}] \underset{(B )}{=} \sum_{(\ell, \tilde{\ell}) \in \mathcal{T}} \omega_\ell \omega_{\tilde{\ell}} \mathbb{E}[e_\ell e_{\tilde{\ell}}] = V.
\]
Because (B) fixes the entries of $\Omega$ on $\mathcal T$, problem \eqref{eq:defining-estimator}
minimizes $\sum_{(\ell,\tilde\ell)\notin\mathcal T}\Omega_{\ell\tilde\ell}^2$. These are
exactly the entries that generate estimation error, since
$\hat V-\hat V_0=\sum_{(\ell,\tilde\ell)\notin\mathcal T}\Omega_{\ell\tilde\ell}\,e_\ell
e_{\tilde\ell}$ is mean-zero noise. We follow Rao and call  this approach minimum norm quadratic unbiased
estimation (MINQUE).

Our estimator is versatile. It accommodates unbalanced panels, many controls
with potentially highly heterogeneous leverage, and complex dependence
structures. To the best of our knowledge, no existing estimator accommodates
both many controls and two-way clustering, although several estimators are
robust to one of these features. \cite{cattaneo2018inference} propose an unbiased variance estimator for
models with many controls and independent heteroskedastic errors. We show
below that, under independent errors, our estimator coincides with theirs.
\cite{cameron2011robust} and \cite{davezies2025analytic} develop variance
estimators that allow for two-way dependence, but do not accommodate
high-dimensional covariates.

\begin{figure}[h]
\begin{center}
\includegraphics[width=0.9\textwidth]{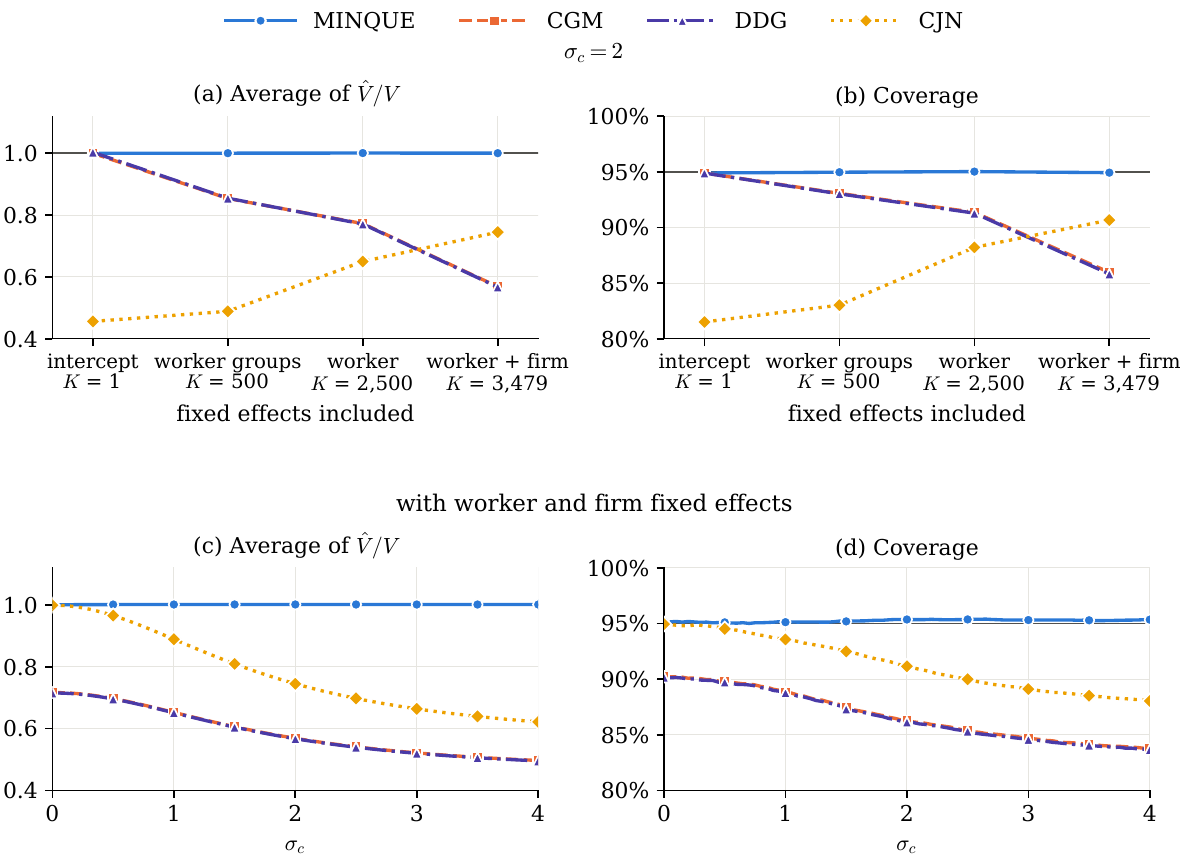}
\caption{Variance estimators in the simulated worker-firm panel}
\label{fig:simulation}
\end{center}
{\small Relative average size of the variance estimators and coverage of the corresponding confidence sets for different degrees of dependence heterogeneity, governed by $\sigma_c$. CGM denotes the estimator of \cite{cameron2011robust}, DDG that of \cite{davezies2025analytic}, CJN that of \cite{cattaneo2018inference}, and MINQUE the estimator proposed in this paper. No estimator produces a nonpositive variance estimate in any simulated samples.}
\end{figure}

\paragraph{Simulation results.}
To see the problem and the solution at work, consider matched worker--firm data with
two-way fixed effects and two-way clustering (details in Online Appendix~\href{https://www.dropbox.com/scl/fi/twffxpknlomlms08vsiw5/online_appendix.pdf?rlkey=rqwxqtyzb9bitv1swsa94n0ah&dl=0}{OA.2}).
Observation $(i,f)$ is the job of worker $i$ at firm $f$, and
\[
y_{if}=\alpha_i+\psi_f+\beta x_{if}+e_{if},\qquad e_{if}=u_iv_f+c_fx_{if}+\varepsilon_{if},
\]
where $x_{if}\sim\text{Bernoulli}(1/2)$ is a randomly assigned productivity tool and the
fixed effects $\alpha_i$, $\psi_f$ capture worker and firm innate productivity; in the simulations they are set to zero in order for model without fixed effects to be correctly specified. The factor $u_iv_f$, with
$u_i,v_f$ independent $N(0,1)$, creates within-worker and within-firm dependence that is
exchangeable across workers and firms. The term $c_fx_{if}$, with $c_f\sim N(0,\sigma_c^2)$,
is a temporary firm state that amplifies or attenuates the effect of the tool. It makes the
errors heteroskedastic and the within-firm dependence differ across firms, so $\sigma_c$
governs the departure from exchangeability. The last term is an idiosyncratic shock. The
simulated network has highly heterogeneous leverage and connectivity.
Figure~\ref{fig:simulation} compares MINQUE with the estimators of \citet{cameron2011robust}
(CGM), \citet{davezies2025analytic} (DDG) and \citet{cattaneo2018inference} (CJN), as the number of included
fixed effects grows from an intercept to worker and firm effects (panels a and b,
$\sigma_c=2$) and as $\sigma_c$ varies with worker and firm effects (panels c and d).

Three findings stand out. First, MINQUE is unbiased and its confidence sets have close to
nominal coverage in every design. Second, CGM and DDG, which were designed for a fixed number
of controls, work well with an intercept only, but they understate the variance more and
more as fixed effects are added and the residualized panel becomes more unbalanced. With
worker and firm effects they understate it even when $\sigma_c=0$. Third, CJN, which was
designed for independent errors, understates the variance in the presence of clustering, except when the errors are exchangeable ($\sigma_c=0$). In fact, later in Section~\ref{sec: two-way clustering}, we show that with fixed effects and exchangeable errors, no clustering 
adjustment is needed (Proposition~\ref{prop: exchangeable}). 

\subsection{Analytical characterization of MINQUE estimator}\label{subsec: analytic}

Consider the optimization problem in \eqref{eq:defining-estimator}. First,
the set of matrices $\Omega$ satisfying restrictions (A) and (B) is
nonempty, since it always contains $\Omega_0=\omega\omega'$. This choice yields the
uninformative variance estimator $\hat V_{bad}=(\omega'\hat e)^2=(\sum_\ell \omega_\ell e_\ell)^2$. Although this estimator is unbiased, it is not consistent and therefore
cannot be used for inference. Nevertheless, the feasibility of this choice
establishes that the constraint set is nonempty. Since the constraint set is
linear and the objective function is quadratic, the optimization problem
always admits a solution.

Define the $n^2\times1$ vector $v=\operatorname{vec}(\Omega)$, with $v_{\ell,\tilde\ell}$ denoting the component corresponding to $\Omega_{\ell\tilde\ell}$. Constraint (A) is equivalent to
$(M\otimes M)v=v.$
Let $S$ be the $|\mathcal T|\times n^2$ selection matrix that retains components $v_{\ell,\tilde\ell}$ with $(\ell,\tilde\ell)\in\mathcal T$ and drops all others. Then constraint (B) is
$Sv=S\operatorname{vec}(\Omega_0).$
Hence any $v$ satisfying (A) and (B) must satisfy
$$S(M\otimes M)v=S\operatorname{vec}(\Omega_0),
\mbox{   or }
Av=b, \mbox{  where  }
A=S(M\otimes M), b=S\operatorname{vec}(\Omega_0).$$

As shown above, this system is feasible. Its minimum-norm solution is the Moore--Penrose solution
$v^*=A'(AA')^+b.$ Since $M$ is a projection matrix,
$$
v^*=(M\otimes M)S'q^*,
\qquad
q^*=G^+S\operatorname{vec}(\Omega_0),
\qquad
G=S(M\otimes M)S'.$$
Let $Q^*$ be the $n\times n$ matrix with the entries of $q^*$ on $\mathcal T$ and zeros elsewhere, so that $\operatorname{vec}(Q^*)=S'q^*$ and $v^*=\operatorname{vec}(MQ^*M)$. It is easy to see that  matrix $\Omega=MQ^*M$ satisfies conditions (A)  and (B) and thus solves \eqref{eq:defining-estimator}:
\begin{align}
    \hat V&=\hat e'Q^*\hat e=\sum_{(\ell,\tilde\ell)\in\mathcal{T}}q^*_{\ell\tilde\ell}\,\hat e_\ell\hat e_{\tilde\ell},\label{eq: explicit formula minque}\\
    Gq^*&=S\operatorname{vec}(\Omega_0).\label{eq:minque-system}
\end{align}
Formula~\eqref{eq: explicit formula minque} specializes the general solution of \cite{rao1971estimation} to a covariance parameterized by its entries on $\mathcal{T}$.
We analyze consistency through $\Omega$ and compute the estimator using \eqref{eq:minque-system}.

\paragraph{Interpretation.}We observe that the formula \eqref{eq: explicit formula minque} is a quadratic form in the residuals that uses only products of residuals corresponding to potentially correlated observations, $(\ell,\tilde\ell)\in\mathcal{T}$. In fact, if we consider the class of estimators $\sum_{(\ell,\tilde\ell)\in\mathcal T}q_{\ell\tilde\ell}\hat e_\ell\hat e_{\tilde\ell}$, then the estimator formed using the MINQUE weights $q^*$ is the unbiased estimator in this class.

It is useful to compare it with the naive estimator $\hat{V}_{naive}=\sum_{(\ell,\tilde\ell)\in\mathcal T} \omega_\ell\omega_{\tilde\ell}\hat e_\ell\hat e_{\tilde\ell} = \hat e'Q_{naive}\hat e$, where $\operatorname{vec}(Q_{naive})=S'S\operatorname{vec}(\Omega_0)$. Here the $n^2\times n^2$ matrix $S'S$ simply zeros out the elements corresponding to $(\ell,\tilde\ell)\notin\mathcal{T}$. More generally, suppose we start with arbitrary weights $q=(q_{\ell,\tilde\ell})$ on $\mathcal{T}$. Using residuals instead of errors transforms these weights according to
$$\E[\sum_{(\ell,\tilde\ell)\in\mathcal{T}}q_{\ell,\tilde\ell}\hat e_{\ell}\hat e_{\tilde\ell}]=\sum_{(\ell,\tilde\ell)\in\mathcal{T}}(Gq)_{\ell,\tilde\ell}\,\E[e_{\ell} e_{\tilde\ell}].
$$
The operator $G=S(M\otimes M)S'$ therefore describes how residualization changes the weights. Here $M\otimes M$ residualizes both indices, while $S$ restricts the resulting weights to elements in $\mathcal{T}$. Thus, if we want the effective weights on the error covariance to equal those of the true variance, i.e., $\omega_\ell\omega_{\tilde\ell}$, we should choose weights on the residuals that invert this transformation. This is exactly what MINQUE weights do by applying the inverse of $G$ to the desired weights.

\subsection{Computation}\label{subsec:computation}
Forming or inverting $G$ in \eqref{eq:minque-system} is impractical when $|\mathcal T|$ is large. In the dense  panels of Section~\ref{sec:calibrated} with about 3,000 reads, $\mathcal T$ contains about 170,000 pairs, and $G$ would have about $3\times 10^{10}$ entries.

We therefore solve \eqref{eq:minque-system} by the conjugate gradient method, which uses $G$
only through products $Gq$. Given a vector $q$ of weights on $\mathcal T$, let $Q$ be the
$n\times n$ matrix with $\operatorname{vec}(Q)=S'q$. Then $Gq=S(M\otimes M)\operatorname{vec}(Q)=S\operatorname{vec}(MQM)$,
that is, $Gq$ collects the entries of $MQM$ at the pairs in $\mathcal T$. Computing $MQM$
amounts to residualizing the columns of $Q$ on the controls and then the rows of the result.
Each iteration therefore costs $2n$ residualizations and stores $n\times n$ matrices, but
never a $|\mathcal T|\times|\mathcal T|$ matrix.

The conjugate gradient method applies because $G$ is symmetric and positive semidefinite and
the system \eqref{eq:minque-system} has a solution. Started from $q=0$, its iterates stay in the
range of $G$ and converge to the minimum-norm solution
$q^*$. When $G$ is singular, other solutions exist, but all
of them yield the same estimator. We use the standard conjugate
gradient iteration \citep[Algorithm~5.2]{nocedal2006numerical} and stop
when the norm of $Gq-S\operatorname{vec}(\Omega_0)$ is below $10^{-9}$ times the norm of
$S\operatorname{vec}(\Omega_0)$ in the simulations, and below $10^{-12}$ times that norm in
the application of Section~\ref{sec:empirical}. In the simulations of
Section~\ref{sec:calibrated} and in the application, the method converges in at most 220
iterations, which takes less than a minute on a single CPU core on an Apple M2 Pro laptop.\footnote{More specifically, in our simulations, the slowest panel with $n=3{,}000$ observations takes 33 seconds on a single CPU core, and takes 36 minutes when we increase to $n=30{,}000$ observations.} 

\section{Main consistency theorem}

\label{sec: consistency}

As shown in the previous section, the MINQUE variance estimator defined in \eqref{eq:defining-estimator} always exists and is unbiased. It adapts readily to arbitrary regressors and cluster error-dependence structures. In this section, we establish general high-level conditions for consistency. Section~\ref{sec: indep and one-way} verifies these conditions in two familiar settings, independent errors and one-way clustering, where consistent variance estimators are already available. Section~\ref{sec: two-way clustering} studies two-way fixed effects with two-way clustering, a setting in which, to the best of our knowledge, no consistent variance estimator is currently known.

We previously introduced the infeasible estimator $\hat V_0=\sum_{(\ell,\tilde\ell)\in\mathcal T}\omega_\ell\omega_{\tilde\ell}e_\ell e_{\tilde\ell}$. The difference $\hat V-\hat V_0=\sum_{(\ell,\tilde\ell)\notin\mathcal T}\Omega_{\ell,\tilde\ell}e_\ell e_{\tilde\ell}$ is mean-zero noise. The theorem below establishes conditions under which we have ratio convergence $\frac{\hat V-\hat V_0}{V}\to^p0$. For this, we need three main assumptions, namely a condition on well-dispersed treatment, a condition on the leverage of correlated observations, and moment conditions on the errors.

\begin{ass}[Spread-out treatment]\label{ass:weights}
Along the sequence of samples,
\begin{equation}\label{eq:general-dispersion}
 \frac{\|S\operatorname{vec}(\Omega_0)\|^2}{\|\operatorname{vec}(\Omega_0)\|^2}
 =
 \frac{\sum_{(\ell,\tilde{\ell})\in\mathcal T}\omega_\ell^2\omega_{\tilde{\ell}}^2}
 {(\boldsymbol\omega'\boldsymbol\omega)^2}
 \longrightarrow 0.
\end{equation}
\end{ass}

As a reminder, \(\boldsymbol\omega=(X'MX)^{-1}X'M\) is the vector of weights associated with the main regressor after partialling out the controls. Assumption \ref{ass:weights} is an asymptotic negligibility condition. It requires the residualized treatment variation to be sufficiently dispersed across observations, so that no collection of mutually dependent components makes a non-negligible contribution to \(\hat\beta_{\mathrm{OLS}}\). Conditions of this type are standard in establishing the asymptotic normality of \(\hat\beta_{\mathrm{OLS}}\).

\begin{ass}[Positive eigenvalues of $G$]\label{ass:gap}
There is an absolute constant $\eta>0$, independent of the sample size, such that for $G=S(M\otimes M)S',$
\[ \min_{x:(M\otimes M)x=x}\frac{x'S'GSx}{x'S'Sx} \geq \eta.
\]
That is, the smallest eigenvalue of $G$ on the range of $S(M\otimes M)$ is bounded away from zero.
\end{ass}

The matrix $G$ has dimension $|\mathcal T|\times|\mathcal T|$ and is the submatrix of $M\otimes M$ obtained by restricting both rows and columns to indices in $\mathcal T$. Its entry corresponding to row $(\ell,\tilde\ell)$ and column $(\ell_1,\tilde\ell_1)$ is $G_{(\ell,\tilde\ell),(\ell_1,\tilde\ell_1)} = M_{\ell\ell_1}M_{\tilde\ell\tilde\ell_1}.$ Since $M\otimes M$ is a projection, all eigenvalues of $G$ lie in $[0,1]$.

As we discussed in the previous section, the matrix $G$ maps the weights placed on residual products into the effective weights placed on error covariances. It records how partialling out mixes products across pairs of observations. Constructing appropriate weights for a feasible quadratic form therefore requires inverting $G$. For the MINQUE weights to remain well behaved, the relevant eigenvalues of $G$ must be bounded away from zero. However, the weights we need to match have additional structure. They arise from the OLS regression and belong to the range of $S(M\otimes M)$. As we show in the one-way and two-way clustering settings, $G$ may have zero eigenvalues without necessarily invalidating consistency of the OLS variance estimator. What matters is the behavior of $G$ on these ``partialled-out'' weights.

\begin{ass}[Moment conditions]\label{ass:mom}
There exist absolute constants \(c>0\) and \(C<\infty\), independent of
the sample size, such that
\begin{enumerate}[label=(\roman*),leftmargin=2em]
\item the smallest eigenvalue of \(\Var(e)\) is at least \(c\), and
\item
$
\left\|\Var\!\left[(e_\ell e_{\tilde\ell})_
{(\ell,\tilde\ell)\notin\cT}\right]\right\|\leq C.
$
\end{enumerate}
\end{ass}

Part (i) of Assumption \ref{ass:mom} provides a lower bound for the
variance of \(\hat\beta_{\mathrm{OLS}}\). In particular,
\[
V=\boldsymbol\omega'\Var(e)\boldsymbol\omega
\geq c\,\boldsymbol\omega'\boldsymbol\omega
= c(X'MX)^{-1}.
\]
Thus, the variance of \(\hat\beta_{\mathrm{OLS}}\) cannot be
substantially smaller than it would be in a model with the same
regressors and i.i.d. errors.

Part (ii) restricts fourth moments and the extent of tail dependence
across the error products that are uncorrelated by construction. It can
equivalently be expressed as
$\Var(e'Ae)\leq C\|A\|_F^2$
for every nonrandom symmetric matrix \(A\) satisfying
\(A_{\ell\tilde\ell}=0\) for all
\((\ell,\tilde\ell)\in\cT\). For any such \(A\),
\(\E[e'Ae]=0\).

\begin{thm}\label{thm:main}
Under Assumptions~\ref{ass:weights}, \ref{ass:gap}, and
\ref{ass:mom},
$$\frac{\hat V-\hat V_0}{V}\xrightarrow{L^2}0.$$

\end{thm}

Note that Assumption~\ref{ass:gap} also provides a guarantee of efficient computation. Since $S$ selects coordinates and $M\otimes M$ is an orthogonal projection, all eigenvalues of $G$ are at most one, and on the range of $G$ they are at least the constant $\eta$ of Assumption~\ref{ass:gap}. The conjugate gradient iterates of  Section~\ref{subsec:computation} therefore satisfy $\|q_k-q^*\|_G\le 2\bigl\{(1-\sqrt\eta)/(1+\sqrt\eta)\bigr\}^k\|q^*\|_G$ \citep[Section~5.1]{nocedal2006numerical}, where $\|v\|_G^2=v'Gv$. 

\section{ Independent and one-way clustered data}\label{sec: indep and one-way}
\subsection{Independent errors}
Suppose we consider regression \eqref{eq: OLS regression} with errors independent across observations, as in Example~\ref{ex: independent}. In this case,
$\mathcal T=\{(\ell,\ell)\}, |\mathcal T|=n,$
and
$G=M\circ M$
is the $n\times n$ matrix with entries $G_{\ell\tilde\ell}=M_{\ell\tilde\ell}^2$, where $\circ$ denotes the Hadamard product. In this setting, the MINQUE estimator has the explicit form
\begin{align}\label{eq: our est in independent case}
    \hat V=(\hat e\circ\hat e)'G^+(\omega\circ\omega)=\sum_{\ell,\tilde\ell}G^+_{\ell,\tilde\ell}\hat e_\ell^2\omega_{\tilde\ell}^2; ~~~\hat e=M(Y-\beta_0X)=Me
\end{align}
and matrix $G^+$ is a generalized inverse of  $G=M\circ M$. 

It is relatively easy to check that the resulting estimator is unbiased for $V=\sum_{\ell}\omega_\ell^2\E[e^2_\ell]=\sum_{\ell}\omega_\ell^2\sigma^2_\ell.$ Indeed, $GG^+$ is the projection onto the range of $G$, which equals the range of $S(M\otimes M)$ and so contains $\omega\circ\omega=S(M\otimes M)\operatorname{vec}(\Omega_0)$. Thus
$$\E\hat V=\E\sum_{\ell,\tilde\ell}G^+_{\ell,\tilde\ell}(\sum_k M_{\ell,k}e_k)^2\omega_{\tilde\ell}^2=\sum_{\ell,\tilde\ell,k}G^+_{\ell,\tilde\ell} M_{\ell,k}^2\sigma_k^2\omega_{\tilde\ell}^2=\sum_{k}\sigma_k^2\big[GG^+(\omega\circ\omega)\big]_k=V.
$$
This is the MINQUE of \cite{rao1970estimation}, as was previously noted by \cite{bera2002some}. This estimator was derived independently by  \cite{cattaneo2018inference}, who also showed it is valid with many regressors. What is new here is the computation without inverting $G$ and the primitive design condition in Theorem~\ref{thm: independent}. The following result adapts Theorem~\ref{thm:main} to this setting. To do so, we first state a lemma that guarantees the consistency of the infeasible estimator, and then apply Theorem~\ref{thm:main} to obtain consistency of MINQUE.

\begin{lemma}\label{lem:oracle-independent}
Assume model \eqref{eq: OLS regression} with independent observations satisfying (i) $\frac{\sum_{\ell}\omega_\ell^4}{(\sum_{\ell}\omega^2_\ell)^2}\to 0$, and
     (ii) $\min_\ell\E[e_\ell^2]\geq c>0$ and $\max_\ell\E[e_\ell^4]\leq C<\infty$. Then $\frac{\hat V_0}{V}\to^p 1$.
\end{lemma}
In the setting of independent errors, condition (i) is equivalent to Assumption~\ref{ass:weights} and condition (ii) implies  Assumption~\ref{ass:mom}. Hence we have the following corollary.
\begin{corol}\label{cor:independent}
Under the assumptions of Lemma~\ref{lem:oracle-independent}, if in addition the minimal eigenvalue of $G$ is at least $\eta>0$, then $\frac{\hat V}{V}\to^p 1$.
\end{corol}

\cite{cattaneo2018inference} also require that the minimal eigenvalue of $G$ is uniformly separated from zero, and  provide a sufficient condition $\min_{\ell}M_{\ell\ell}>1/2$ for invertibility of $G$. While useful for general regressors, this leaves open when the condition holds in a sparse and highly  unbalanced panels, such as employer-employee or teacher-student matched data, when $M$ is two-way fixed effect annihilator.   We derive a sufficient condition for the eigenvalue condition of Corollary~\ref{cor:independent} when $M$ is the residual-maker for two-way fixed effects in an unbalanced panel. It imposes a requirement on minimal number of observation with the same time/unit indexes to guarantee that the leverage of each observation in partialling out fixed effects is bounded. 

\begin{thm}\label{thm: independent}
    Assume that observation index can be written as
\(\ell=(i,t)\), and  $M$ is the operator projecting  two-way fixed effects. Assume that every observation lies in an observed balanced subpanel with at least
three units and three periods, then the minimal eigenvalue of $G=M\circ M$ is not smaller than $\frac{1}{972}$.
\end{thm}
Together with Corollary~\ref{cor:independent}, MINQUE is therefore consistent in any panel in which every observation lies in such a subpanel. \cite{verdier2020estimation} found a  sufficient condition for the  condition $\min_{\ell}M_{\ell\ell}>\frac12$ of \cite{cattaneo2018inference}, namely, he required that any observation comes with either $(3,5)$ or $(4,4)$ or $(5,3)$ balanced subpanel. We weaken this requirement to $(3,3)$ subpanel, as we allow some $M_{\ell\ell}$ to be below $\frac12$, and directly characterize the minimal eigenvalue of $G$. 

\subsection{One-way clustered data}
Consider an unbalanced panel model
\begin{align}\label{eq: tqo wat fe regression}
    y_{it}=\alpha_i+\mu_t+\beta x_{it}+e_{it},
\qquad
\ell=(i,t)\in\mathcal O\subseteq\{1,\ldots,N\}\times\{1,\ldots,T\}.
\end{align}
The data may be longitudinal or arise from matched student-teacher or employer-employee records. In matched settings, the panel is often highly unbalanced, and the operator $M$ that partials out the two-way fixed effects $(\alpha_i,\mu_t)$ has a complicated leverage structure. Although fixed effects absorb a large part of within-unit dependence, researchers may still expect errors for observations belonging to the same unit to be correlated. We therefore take
\begin{align}\label{eq: one way clustering set}
    \mathcal T=\{(\ell,\tilde\ell):\ell=(i,t),\ \tilde\ell=(i,s)\}\subset\mathcal{O}\times\mathcal{O}.
\end{align}
Let $T_i$ denote the set of indices $t$ for which $(i,t)\in\mathcal O$ is observed. With a slight abuse of notation, we also use $T_i$ for its cardinality. This setting is commonly referred to as one-way clustering, with $i$ denoting cluster identity. The variance of $\hat\beta_{\mathrm{OLS}}$ is
\[
V=\sum_i\sum_{t,s\in T_i}\omega_{it}\omega_{is}\E[e_{it}e_{is}]
=
\sum_{(\ell,\tilde\ell)\in\mathcal T}
\omega_\ell\omega_{\tilde\ell}\E[e_\ell e_{\tilde\ell}].
\]

In a setting with one-way clustering researchers often use clustered standard errors that come from the following estimator of variance
\[
\hat V_{\mathrm{naive}}
=
\sum_i\Big(\sum_{t\in T_i}\omega_{it}\hat e_{it}\Big)^2,
\]
or some modification of it including degree of freedom adjustment. This would be a reasonable suggestion when a model has only unit fixed effects, or data is a balanced panel. In highly unbalanced and heteroskedastic settings with two-way fixed effects, a naive extension of cluster-robust standard errors,
$\hat V_{\mathrm{naive}}$
does not deliver valid inference. The problem is not only the need for observation-specific degrees-of-freedom adjustments. Residuals may also be correlated across clusters and exhibit within-cluster dependence different from that of the original errors. \cite{verdier2020estimation} provide a comprehensive simulation study documenting the limitations of existing inference methods in such settings. \cite{verdier2020estimation} propose using an estimator of $\beta$ different from OLS, and generally less efficient, for which cluster dependence can be recovered from the residuals and a valid variance estimator constructed.

\citet[Lemma 2.1]{kolesar2026cluster} show that the minimum-norm correction invariant on both sides (MINQUE) solves a Khatri–Rao system, and that dropping invariance on one side gives the leave-one-cluster-out correction similar to  \cite{kline2020leave} and \cite{anatolyev2023testing}. They recommend the latter because the former is costly to compute and may fail to exist, and note that sufficient conditions for invertibility under clustering are unknown. Theorem~\ref{thm: one way cluster}  shows that invertibility is not needed. When the system is singular, as it is with unit fixed effects, MINQUE still exists and is consistent under a bound on the eigenvalues of $G$ on the relevant subspace, and its computation is fast. 

We now interpret the assumptions of Theorem~\ref{thm:main} in the setting with two-way fixed effect regression \eqref{eq: tqo wat fe regression} with one-way clustering \eqref{eq: one way clustering set}. Let $\omega_i$ be the $T_i\times1$ vector collecting $\omega_{it}$, $t\in T_i$. As in the case of independent errors, we first state a lemma that guarantees the consistency of the infeasible estimator, and then apply Theorem~\ref{thm:main} to obtain consistency of MINQUE. The lemma uses the following assumption on the errors.

\begin{ass}\label{ass: errors in one way}
The cluster vectors $e_i=(e_{it})_{t\in T_i}$ are independent and centered, with
$cI\preceq\Sigma_i=\E[e_ie_i'],$ and $
\sup_{|b|=1}\E[(b'e_i)^4]\le C.$

\end{ass}

\begin{lemma}\label{lem:oracle-oneway}
Assume model \eqref{eq: tqo wat fe regression} with one-way clustering \eqref{eq: one way clustering set} satisfying $\frac{\max_i\|\omega_i\|^2}{\sum_i\|\omega_i\|^2}\to0$ and Assumption~\ref{ass: errors in one way} holds.
Then $\frac{\hat V_0}{V}\to^p 1$.
\end{lemma}

In the setting of one-way clustering, condition on weights is equivalent to Assumption~\ref{ass:weights}, that is, every cluster is asymptotically negligible. This condition is commonly imposed to establish asymptotic normality of $\hat\beta_{\mathrm{OLS}}$. It restricts how the weights are spread across clusters, and it places no restriction on how they vary within a cluster.  Assumption~\ref{ass: errors in one way}, puts a weak restriction on within-cluster error moments and implies Assumption~\ref{ass:mom} for the one-way clustering setting. Hence we have the following corollary.
\begin{corol}\label{cor:oneway}
Under the assumptions of Lemma~\ref{lem:oracle-oneway}, if in addition Assumption~\ref{ass:gap} holds, then $\frac{\hat V}{V}\to^p 1$.
\end{corol}

Finally, we give a simple sufficient condition for Assumption~\ref{ass:gap} when $M$ is the two-way fixed-effect annihilator and errors are one-way clustered.
\begin{thm}\label{thm: one way cluster} In a regression \eqref{eq: tqo wat fe regression} with one way clustering \eqref{eq: one way clustering set},
suppose every unit $i$ is observed in at least two periods and, for every pair of distinct periods $t,s\in T_i$, there exist at least two other units $j$ and $k$ observed in both periods, so that $t,s\in T_j\cap T_k$. Then Assumption~\ref{ass:gap} holds. 
\end{thm}
Similar to Theorem~\ref{thm: independent}, Theorem~\ref{thm: one way cluster} guarantees that the generalized inverse of the matrix $G$ is bounded on the set of weights induced by two-way residualized regressors. The condition is stated in terms of how balanced the panel structure is. Together with Corollary~\ref{cor:oneway}, MINQUE is therefore consistent in any panel that satisfies the condition of Theorem~\ref{thm: one way cluster}.

\section{Two-way clustering}\label{sec: two-way clustering}

In this section, we consider a two-way fixed-effects regression with two-way clustering. We consider unbalanced panels with observations indexed by $\ell=(it)\in\mathcal{O}$, where $\mathcal{O}$ is the set of observed indices. Let $N_t$ denote the set of indices $i$ such that $(it)$ is observed, and $T_i$ the set of indices $t$ such that $(it)$ is observed. Suppose we estimate a correctly specified regression on an unbalanced panel,
\begin{align}\label{eq: two way fixed eff regression}
y_{it}=\alpha_i+\mu_t+\beta x_{it}+e_{it}, \qquad (i,t)\in\mathcal{O}\subseteq \{1,\ldots,N\}\times\{1,\ldots,T\},
\end{align}
where, for simplicity, we assume that $x_{it}$ is a fixed scalar regressor, although the results are easily generalized to a fixed regressor of finite dimension. Two-way clustering means that
$$\E[e_{it}e_{js}]=0  \mbox{  whenever both  } i\neq j \mbox{ and  }t\neq s.$$
This type of regression is common. For example, suppose that $y_{it}$ is an educational outcome for student $i$ in the classroom of teacher $t$, while $x_{it}$ is a treatment applied to the student at that time. In this setting, $\alpha_i$ captures the student's unobserved ability, while $\mu_t$ captures the teacher's average value added. At the same time, we may believe that additive fixed effects do not capture the full extent of dependence among outcomes of students in the same classroom or among outcomes of the same student across different teachers, while declining to model this dependence directly.

In fact, researchers who expect two-way dependence very often include two-way fixed effects and use some form of two-way clustering. We searched papers published in \textit{the Quarterly Journal of Economics} from 2016 to 2026 and found 80 papers containing 297 distinct regression specifications that use two-way clustering. Looking more closely at these specifications, we found that 51 include two-way fixed effects that exactly coincide with the two clustering dimensions, for example a panel regression clustered by firm and year and controlling for firm and year fixed effects. An additional 94 specifications include fixed effects along both clustering dimensions, but at a different level, for example clustering by firm and year while controlling for industry and year fixed effects, or for firm and industry-by-year fixed effects. 38 specifications include one-way fixed effects along one of the clustering dimensions.

There are several commonly used two-way clustered variance estimators, including those proposed in \cite{cameron2011robust, davezies2025analytic, mackinnon2021wild}. The idea behind these estimators is typically based on the following decomposition of the variance
\[
V=\E\Big(\sum_{(i,t)\in\mathcal{O}}\omega_{it}e_{it}\Big)^2
=\sum_{t=1}^T\E\Big(\sum_{i\in N_t}\omega_{it}e_{it}\Big)^2
+\sum_{i=1}^N\E\Big(\sum_{t\in T_i}\omega_{it}e_{it}\Big)^2
-\sum_{(i,t)\in\mathcal{O}}\omega_{it}^2\E[e_{it}^2]
=V_C+V_R-V_D.
\]
The labels $R$, $C$, and $D$ stand for `row', `column', and `diagonal' when the observed indices $\mathcal{O}$ are placed on their natural grid. The previously proposed estimators use this decomposition by estimating $V_R$, $V_C$, and $V_D$ with plug-in analogues that replace $e_{it}$ by residuals, sometimes with degrees-of-freedom adjustments and/or modifications ensuring that the final variance estimate is positive.

Existing consistency results for variance estimators often rely on the exchangeability of the error array ${e_{it}}$. Here, we assume that $e_{it}$ is defined for all possible pairs of indices, including those that are not observed. Exchangeability means that, for any permutation of the indices $1,\ldots,N$ and any permutation of the indices $1,\ldots,T$, the permuted error array has the same joint distribution as the original array. In the presence of two-way fixed effects, however, this assumption has a particularly strong implication.

\begin{prop}\label{prop: exchangeable}
In an unbalanced two-way fixed-effect regression \eqref{eq: two way fixed eff regression} with two-way clustering, if the errors are exchangeable, then no clustering adjustment is needed.
\end{prop}

This follows from two observations. First, since $\omega_{it}$ is the partialled-out regressor, we have $\sum_{t\in T_i}\omega_{it}=0$ for every $i$ and $\sum_{i\in N_t}\omega_{it}=0$ for every $t$. Second, exchangeability implies a high degree of homogeneity, such that the following quantities are invariant across indices
\[
\sigma^2=\Var(e_{it}),\qquad
\sigma_R=\Cov(e_{it},e_{is}),\qquad
\sigma_C=\Cov(e_{it},e_{jt}); \qquad s\neq t,\ i\neq j.
\]
Define
$\sigma_*^2:=\sigma^2-\sigma_R-\sigma_C$. Then
\begin{align}
    V=\sigma^2\sum_{(it)\in \mathcal{O}}\omega_{it}^2+\sigma_C\sum_{t=1}^T\sum_{i\neq j,\in N_t}\omega_{it}\omega_{jt}+\sigma_R\sum_{i=1}^N\sum_{s\neq t,\in T_i}\omega_{it}\omega_{is}=\\ =\sigma^2_*\sum_{(it)\in \mathcal{O}}\omega_{it}^2+\sigma_C\sum_{t=1}^T\Big(\sum_{i\in N_t}\omega_{it}\Big)^2+\sigma_R\sum_{i=1}^N\Big(\sum_{t\in T_i}\omega_{it}\Big)^2=\sigma^2_*\sum_{(it)\in \mathcal{O}}\omega_{it}^2
\end{align}
This is an exact finite-sample statement, regardless of whether the panel is balanced. The common row and column components are removed by the fixed effects, so after partialling out, the covariance structure is exactly the same as if the original errors were homoskedastic and mutually uncorrelated with variance $\sigma_*^2$. In this case, the two-way cluster components contribute zero to the variance.

This result explains an initially surprising finding in the simulations reported in Figure~\ref{fig:simulation}. The estimator proposed by \cite{cattaneo2018inference} estimates the variance well despite not being designed for correlated errors with two-way clustering when the errors are exchangeable ($\sigma_c=0$ in the simulations). In contrast, when errors are not exchangeable and two-way fixed effects are present, the estimators of \cite{cameron2011robust} and \cite{davezies2025analytic} do not work in general. The problem is especially pronounced in highly unbalanced panels because leverage can vary substantially across observations and clusters, and this cannot be corrected by a simple degrees-of-freedom adjustment, as shown in Figure~\ref{fig:simulation}.

The argument above is not against these estimators when they are used in the settings for which they were designed, but rather against relying on the exchangeability assumption, which is quite strong and has several undesirable implications. It imposes homoskedasticity, which many applied researchers would find restrictive, and also a high degree of homogeneity in the dependence structure, which may be unrealistic. Our variance estimator applies to two-way fixed-effect regressions with two-way clustering without imposing exchangeability and remains applicable in highly unbalanced data sets.

\subsection{CLT for two-way dependence}

The result of this subsection is somewhat tangential to our main goal of constructing a variance estimator. However, since we do not impose exchangeability, and given the results of \cite{menzel2021bootstrap} showing that non-Gaussian limiting distributions may arise under two-way dependence, it is useful to characterize conditions under which asymptotic Gaussianity holds in two-way settings.

\begin{ass}\label{ass:sources}
Assume that there are jointly independent random variables
$\{\nu_i\}_{1\le i\le N}$, $\{\tau_t\}_{1\le t\le T}$, and
$\{\eta_{it}\}_{(i,t)\in O}$ such that
\[
e_{it}=e_{it}(\nu_i,\tau_t,\eta_{it}),\qquad
\E[e_{it}]=0,\qquad \E[e_{it}^4]<\infty,\qquad (i,t)\in O.
\]
The functions $e_{it}$ and the distributions of the underlying shocks may differ across units, periods, and panels.
\end{ass}

We use the Hoeffding decomposition to write $e_{it}=a_{it}+b_{it}+q_{it}+\varepsilon_{it}$, where
\begin{align}
a_{it}&=\E[e_{it}\mid\nu_i],~~
b_{it}=\E[e_{it}\mid\tau_t],~~
q_{it}=\E[e_{it}\mid\nu_i,\tau_t]-a_{it}-b_{it},~~
\varepsilon_{it}=e_{it}-\E[e_{it}\mid\nu_i,\tau_t].
\label{eq:layers}
\end{align}
By construction, all four terms are mean zero and mutually uncorrelated for a fixed $(i,t)$. They also characterize the covariance matrix of the full error vector
\[
\Cov(e)=\Cov(a)+\Cov(b)+\mathrm{diag}\big(\E q_{it}^2+\E\varepsilon_{it}^2\big).
\]
The most difficult term to handle is $q_{it}=q_{it}(\nu_i,\tau_t)$, which induces dependence across errors that does not appear through pairwise covariance. We therefore impose some structure on this interaction term.

\begin{ass}[Interaction is bounded in size]\label{ass:interaction}
The interaction $q_{it}(\nu_i,\tau_t)$ can be approximated by sums of products of unit-level and period-level shocks. Specifically, for every $\epsilon>0$, there exist functions $\alpha_i(\nu_i)$ and $\gamma_t(\tau_t)$, which may depend on $\epsilon$ and the panel, and an absolute constant $\Lambda_\epsilon<\infty$, uniform over the panel, units, and periods, such that
\[
\sup_{(i,t)\in \mathcal{O}}\E\Big[\big(q_{it}(\nu_i,\tau_t)-\alpha_i(\nu_i)'\gamma_t(\tau_t)\big)^2\Big]
\le\epsilon^2.
\]
The random vectors $\alpha_i(\nu_i)$ and $\gamma_t(\tau_t)$ are mean zero, $\E[\alpha_i(\nu_i)]=\E[\gamma_t(\tau_t)]=0,$ and their covariance matrices are uniformly bounded
\[
\big\|\Cov(\alpha_i(\nu_i))\big\|\le\Lambda_\epsilon,
\qquad
\big\|\Cov(\gamma_t(\tau_t))\big\|\le\Lambda_\epsilon.
\]
\end{ass}

\begin{ass}\label{ass:dep}
There are constants $\rho,C<\infty$ and $c>0$ such that
\begin{enumerate}[label=(\alph*),leftmargin=2em]

\item $\Var(\varepsilon_{it})\ge c$ and $\E[e_{it}^4]\le C$ for every $(i,t)\in \mathcal{O}$.

\item $\sum_{s\in T_i,\ s\ne t}\abs{\Cov(e_{it},e_{is})}\le\rho$ and $\sum_{j\in N_t,\ j\ne i}\abs{\Cov(e_{it},e_{jt})}\le\rho$ for every $(i,t)\in \mathcal{O}$.

\item For every unit $i$ and every two distinct dates $t\ne s$ in $T_i$, and for every period $t$ and every two distinct units $i\ne j$ in $N_t$,
\[
\sum_{\substack{r,q\in T_i\setminus\{t,s\}\\ r\ne q}}
\abs{\Cov(e_{it}e_{is},\,e_{ir}e_{iq})}\le C;
\qquad
\sum_{\substack{k,l\in N_t\setminus\{i,j\}\\ k\ne l}}
\abs{\Cov(e_{it}e_{jt},\,e_{kt}e_{lt})}\le C.
\]
\end{enumerate}
\end{ass}

Note that Assumption~\ref{ass:dep}(c) becomes restrictive only when $|T_i|\ge4$. Its summands take the form $\big|\E[e_{it}e_{is}e_{ir}e_{iq}]-\E[e_{it}e_{is}]\,\E[e_{ir}e_{iq}]\big|$, and the condition restricts only the sum of terms involving four distinct indices. Products that share observations are therefore unrestricted.

Next we consider a strengthened assumption on the partialled out regressors. Let $\Gamma$ be the $N\times T$ matrix with entry $\omega_{it}$ for $(i,t)\in\mathcal{O}$ and zero otherwise, and let $B=\Gamma\Gamma'$ and $C=\Gamma'\Gamma$. Thus,
\[
B_{ii}=\sum_{t\in T_i}\omega_{it}^2,\qquad
C_{tt}=\sum_{i\in N_t}\omega_{it}^2,\qquad
\tr B=\tr C,\qquad
\norm B_F^2=\norm C_F^2.
\]
We define the effective rank of $B$ as
$\eff(B)=\frac{(\tr B)^2}{\norm B_F^2}$.
\begin{ass}\label{ass:weights-two way}
As the sample size increases, $\eff(B)\to\infty$.
\end{ass}
One can show that $\eff(B)\to\infty$ is equivalent to
$\frac{\lambda_{\max}(B)}{\tr(B)}\to0$.
This assumption essentially rules out a strong factor structure in the regressor. Together with Assumption~\ref{ass:interaction}, it prevents the case of non-Gaussian limits similar to those in \cite{menzel2021bootstrap}.

\begin{thm}[Gaussianity of OLS]\label{thm:clt}
 Under Assumptions~\ref{ass:sources}--\ref{ass:weights-two way},
 \[
    \frac{1}{\sqrt V}(\hat\beta_{OLS}-\beta)
  \Rightarrow N(0,1).
 \]
 Also, $\underline{v}\|\omega\|^2\le V\le\overline{v} \|\omega\|^2$.
\end{thm}

The same assumptions also guarantee the consistency of the infeasible estimator $\hat V_0=\sum_{(\ell,\tilde\ell)\in\mathcal T}\omega_\ell\omega_{\tilde\ell}e_\ell e_{\tilde\ell}$.

\begin{lemma}\label{lem:oracle-twoway}
Assume model \eqref{eq: two way fixed eff regression} with two-way clustering satisfying the assumptions of Theorem~\ref{thm:clt}. Then $\frac{\hat V_0}{V}\to^p 1$.
\end{lemma}

Theorem~\ref{thm:clt} and Lemma~\ref{lem:oracle-twoway} together imply that $(\hat\beta_{OLS}-\beta)/\sqrt{\hat V_0}\Rightarrow N(0,1)$, so the standard inference with Gaussian critical values based on the infeasible estimator would be valid. The next subsection applies Theorem~\ref{thm:main} in the two-way clustering setting and shows that MINQUE is also consistent and gives rise to valid inference. 

\subsection{MINQUE Variance estimator}

\begin{lemma}\label{lem: two way consistency}
Under Assumption~\ref{ass:sources}, Assumptions~\ref{ass:dep} (a)-(b) imply Assumption~\ref{ass:mom}, while Assumption~\ref{ass:weights-two way} implies Assumption~\ref{ass:weights}.
\end{lemma}

\begin{corol}\label{cor:twoway}
Under the assumptions of Lemma~\ref{lem:oracle-twoway}, if in addition Assumption~\ref{ass:gap} holds, then the MINQUE estimator is consistent, that is, $\frac{\hat V}{V}\to^p 1$.
\end{corol}

Finally, we give a sufficient condition for Assumption~\ref{ass:gap} in terms of the structure of the panel. In this setting, it is important to note that the weights, or partialled-out regressors, $\omega_{it}$ satisfy the averaging conditions $\sum_{j\in N_t}\omega_{jt}=\sum_{s\in T_i}\omega_{is}=0$ for every $i$ and $t$. Thus, Assumption~\ref{ass:gap} requires separation of the minimal eigenvalue only on the corresponding subspace of vectors. Namely, consider a $|\mathcal{T}|\times 1$ vector $x$, with entries indexed by pairs $(it,js)\in\mathcal{T}$, where $(it,js)\in\mathcal{T}$ if $i=j$ or $s=t$. The eigenvalue requirement is imposed only on vectors satisfying the averaging property
\[
\sum_{t\in T_i}x_{it,is}=0,\qquad
\sum_{s\in T_i}x_{it,is}=0,\qquad
\sum_{i\in N_t}x_{it,jt}=0,\qquad
\sum_{j\in N_t}x_{it,jt}=0.
\]

\begin{ass}\label{ass:two-design}
Every unit and every period has at least four observations,
$|T_i\cap T_j|\ge4$ for distinct units sharing a period, and
$|N_s\cap N_z|\ge4$ for distinct periods sharing a unit.
\end{ass}

\begin{thm}\label{thm:main- two way}
Under Assumption~\ref{ass:two-design}, for any $|\mathcal{T}|\times 1$ vector $x$ satisfying the averaging property, we have $x'Gx\geq \frac{1}{9}\|x\|^2$, and hence Assumption~\ref{ass:gap} holds.
\end{thm}

\begin{figure}[!t]
    \begin{center}
    \subfloat[Observations that fail the local connectivity conditions]{\includegraphics[width=\linewidth]{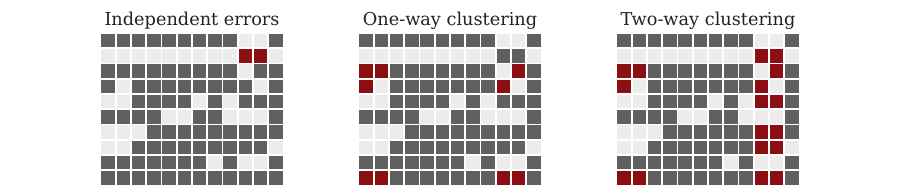}}

    \medskip
    \subfloat[Examples of unbalanced panels that meet all three local connectivity conditions]{\includegraphics[width=\linewidth]{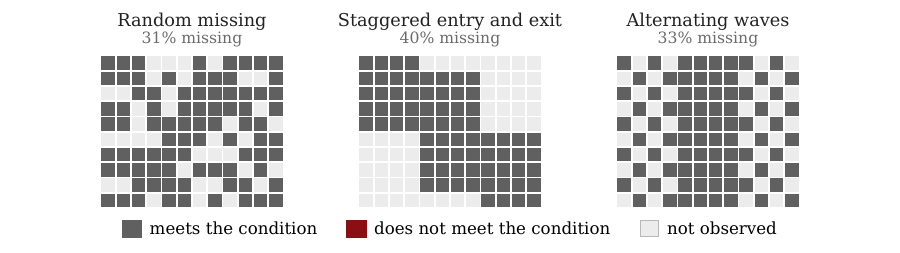}}
    \caption{Illustration of local connectivity with two-way fixed effects and independent errors, one-way clustering, and two-way clustering}
    \label{fig:illustrate-gap}
    \end{center}

    {\small Notes. Each grid is a panel of 10 units (rows) and 12 periods (columns). Panel (a) illustrates one panel, where dark red indicates observations that fail the local connectivity condition under independent errors, one-way clustering, and two-way clustering respectively. Panel (b) illustrates three example panels where all observations satisfy all three local connectivity conditions.}
\end{figure}

Figure~\ref{fig:illustrate-gap} shows examples of unbalanced panels with two-way fixed-effect regressions that either satisfy or violate the local connectivity assumptions that ensure uniform positivity of the relevant eigenvalue of matrix $G$ for independent observations (Theorem~\ref{thm: independent}), one-way clustered observations (Theorem~\ref{thm: one way cluster}), and two-way clustered observations (Theorem~\ref{thm:main- two way}). In all cases, we consider $N=10$ units and $T=12$ periods. Dark gray indicates observed data, while light gray indicates missing observations. Panel (a) displays the same unbalanced panel under the three sets of assumptions and highlights in red the observations that violate the corresponding invertibility condition. Panel (b) displays several designs that satisfy the assumptions of all three theorems.

\section{Calibrated Simulations}
\label{sec:calibrated}

It is worth emphasizing that restricted invertibility of $G$ is a sufficient, but not necessary, condition for consistency. This section shows that  our MINQUE estimator appears to perform very well in simulations even in highly unbalanced settings where the local connectivity condition is clearly violated for many observations.

We calibrate our simulations to the data of \cite{agarwal2023combining}, a large-scale experiment studying the effect of AI assistance on radiologists' performance.\footnote{The data are publicly available at \texttt{osf.io/z7apq}. We use Design 1 of the experiment, which focuses on AI assistance. The experiment also randomized access to patients' clinical history, which we abstract from.} The dataset contains 9,540 ``reads,'' where each read is a match between a radiologist and a case. AI assistance is randomized at the read level, and the outcome of interest measures how the radiologist's assessment differs from a diagnostic standard for that particular read. Because \cite{agarwal2023combining} were able to design and conduct an experiment, the resulting data form a relatively dense panel. Each of 159 radiologists read 60 cases, and each of 324 cases was read by between 17 and 44 radiologists.

Panels arising in observational settings are often much sparser. For example, in an employee-employer panel where each observation corresponds to a job, we may observe only a few jobs per employee because job switching is limited. We therefore use the data of \cite{agarwal2023combining} to calibrate a model for the outcome and then simulate this model on unbalanced panels to examine the coverage properties of the MINQUE estimator.

We consider the model
\begin{equation}\label{eq:cxr-model}
y_{rc}=\mu+\beta\mathrm{AI}_{rc}+\alpha_r+\gamma_c+e_{rc},\qquad e_{rc}=\varepsilon_{rc}+\mathrm{AI}_{rc}(a_r+b_c),
\end{equation}
where $y_{rc}$ is the outcome, measured as the deviation from the diagnostic standard, for radiologist $r$'s read of case $c$, and $\mathrm{AI}_{rc}$ indicates AI assistance. $\mu$ is the average outcome, $\alpha_r$ is the effect of radiologist $r$, and $\gamma_c$ is the effect of case $c$. In the error term, $\varepsilon_{rc}$ is an idiosyncratic read-level shock, while $a_r$ and $b_c$ are radiologist- and case-level shocks that interact with AI assistance. For example, some radiologists may be more effective at using AI, while some cases may be more amenable to AI assistance. To calibrate this model, we further assume that $(\alpha_r,a_r)$ are jointly Gaussian and drawn independently across radiologists, $(\gamma_c,b_c)$ are jointly Gaussian and drawn independently across cases, and $\varepsilon_{rc}$ is Gaussian and drawn independently across reads. These components all have mean zero. 

We estimate the model by maximum likelihood, using the 9,540 reads from the first design of the experiment. The resulting parameters of the calibrated data generating process are reported in Table~\ref{tab:cxr-dgp}. 

\begin{table}[htbp!]
\centering
\caption{Calibrated parameters of model \eqref{eq:cxr-model}}
\label{tab:cxr-dgp}
\begin{tabular}{@{}c@{}}
\toprule
\addlinespace[8pt]
$\mu=21.76\qquad\beta=0.09\qquad\varepsilon_{rc}\sim N(0,\,241.9)$\\
\addlinespace[14pt]
$\begin{pmatrix}\alpha_r\\ a_r\end{pmatrix}\sim N\!\left(0,\begin{bmatrix}28.9 & -5.5\\ -5.5 & 4.3\end{bmatrix}\right)\qquad\qquad
\begin{pmatrix}\gamma_c\\ b_c\end{pmatrix}\sim N\!\left(0,\begin{bmatrix}232.7 & -11.8\\ -11.8 & 17.6\end{bmatrix}\right)$\\
\addlinespace[10pt]
\bottomrule
\end{tabular}
\end{table}

Using this calibrated data-generating process, we generate unbalanced panels by randomly matching radiologists to cases. We vary the degree of unbalancedness across the simulated panels. When we refer to a $k\times m$ panel, we mean a data set with, on average, $k$ observations per case and $m$ observations per radiologist. In particular, we consider sparse $3\times 2$ and $4\times 3$ panels, a $20\times 3$ panel dense along cases but sparse along radiologists, and a dense $20\times 10$ panel. For each panel design, we target a sample size of  $n=3000$.\footnote{For a $k\times m$ panel, we fix $3000/k$ cases and $3000/m$ radiologists and draw the number of reads for each case and each radiologist from a geometric distribution. See Online Appendix~\href{https://www.dropbox.com/scl/fi/twffxpknlomlms08vsiw5/online_appendix.pdf?rlkey=rqwxqtyzb9bitv1swsa94n0ah&dl=0}{OA.3} for more details. } We simulate $1,000$ panels of each type. On each panel, we assign AI assistance to each read independently with probability $p=0.5$, and outcomes are drawn from model~\eqref{eq:cxr-model}.

We examine three regression specifications commonly used by empirical researchers in such settings. First, a researcher may include radiologist and case fixed effects and use one-way clustering by case.\footnote{One possible motivation is that the AI-generated prediction is identical across all observations of a given case, giving the researcher an ex ante reason to expect stronger within-case dependence. In the calibrated model parameters of Table~\ref{tab:cxr-dgp}, indeed the variance of the case-level shock is about four times of the radiologist-level shock. } Second, a researcher may include radiologist and case fixed effects and use two-way clustering by case and radiologist. Third, a researcher may include case fixed effects but replace the radiologist fixed effects with coarser group fixed effects available in the data that do not fully align with either radiologists or cases, again with two-way clustering by radiologist and case.  To construct such groups, we assign the simulated radiologists at random to hospitals, with about 20 radiologists per hospital, and the cases at random to 12 months, and consider hospital-by-month fixed effects. The three regression specifications are
\begin{align*}
\text{Specification 1:}\quad & y_{rc}=\beta\,\mathrm{AI}_{rc}+\alpha_r+\gamma_c+e_{rc}, && \text{clustered by case},\\
\text{Specification 2:}\quad & y_{rc}=\beta\,\mathrm{AI}_{rc}+\alpha_r+\gamma_c+e_{rc}, && \text{clustered by radiologist and case},\\
\text{Specification 3:}\quad & y_{rc}=\beta\,\mathrm{AI}_{rc}+\delta_{h(r)\times t(c)}+\gamma_c+u_{rc}, && \text{clustered by radiologist and case},
\end{align*}
where $\alpha_r$ and $\gamma_c$ are radiologist and case fixed effects, $h(r)$ is the hospital of radiologist $r$, $t(c)$ is the month of case $c$, and $\delta_{h,t}$ are hospital-by-month fixed effects. We note that Specification 2 is correctly specified and matches the true data generating process.  Specifications 1 and 3 deviate slightly from it but their misspecification is small, so they remain useful for understanding the behavior of different variance estimators. In particular, the OLS estimator of $\beta$ remains unbiased in both since AI assistance is randomly assigned. In Specification 3, inference is also valid, because the radiologist effects are left in the errors and accounted for by two-way clustering. Specification 1 doesn't account for dependence within radiologists in its clustering, however, with the parameters of Table~\ref{tab:cxr-dgp}, the radiologist shocks account for on average $1.8\%$ of the variance of $\hat\beta$ across the four panel structures.

\begin{table}[htbp!]
\centering
\begin{threeparttable}
\caption{Rejection rates and bias of variance estimators in calibrated simulations}
\label{tab:cxr-size}
\begin{tabular}{@{}l@{\hspace{1.6em}}rr@{\hspace{1.6em}}rr@{\hspace{1.6em}}rr@{\hspace{1.6em}}rr@{}}
\toprule
 & \multicolumn{2}{c}{$3\times 2$} & \multicolumn{2}{c}{$4\times 3$} & \multicolumn{2}{c}{$20\times 3$} & \multicolumn{2}{c}{$20\times 10$}\\
\cmidrule(r{0.8em}){2-3}\cmidrule(r{0.8em}){4-5}\cmidrule(r{0.8em}){6-7}\cmidrule{8-9}
 & Rej. & $\hat V/V$ & Rej. & $\hat V/V$ & Rej. & $\hat V/V$ & Rej. & $\hat V/V$\\
\midrule
\multicolumn{9}{@{}l}{\makebox[0pt][l]{\textit{Specification 1. Radiologist and case fixed effects, clustered by case}}}\\
\addlinespace[0.25em]
\quad MINQUE & 4.9 & 1.00 & 5.0 & 1.00 & 4.7 & 1.00 & 5.3 & 0.96 \\
\quad Cluster-robust & 15.0 & 0.54 & 6.6 & 0.87 & 5.6 & 0.92 & 5.6 & 0.94 \\
\quad Cluster jackknife, $t_{C-1}$ & 0.0 & 3.99 & 1.0 & 1.77 & 2.3 & 1.39 & 4.8 & 1.04 \\
\quad Cluster jackknife, Hansen & 5.1 & 4.00 & 5.3 & 1.77 & 6.5 & 1.40 & 6.0 & 1.05 \\
\addlinespace[0.8em]
\multicolumn{9}{@{}l}{\makebox[0pt][l]{\textit{Specification 2. Radiologist and case fixed effects, clustered by radiologist and case}}}\\
\addlinespace[0.25em]
\quad MINQUE & 4.9 & 1.00 & 4.9 & 1.00 & 4.6 & 1.00 & 4.7 & 1.00 \\
\quad CGM & 18.7 & 0.45 & 8.3 & 0.78 & 7.3 & 0.82 & 5.6 & 0.93 \\
\quad DDG & 18.7 & 0.45 & 8.3 & 0.78 & 7.3 & 0.82 & 5.6 & 0.93 \\
\quad CV3 & 5.4 & 1.01 & 5.2 & 1.01 & 5.5 & 1.02 & 5.3 & 1.01 \\
\quad CV3, max-se & 0.0 & 3.99 & 1.0 & 1.77 & 2.3 & 1.39 & 4.6 & 1.06 \\
\addlinespace[0.8em]
\multicolumn{9}{@{}l}{\makebox[0pt][l]{\textit{Specification 3. Case and hospital-by-month fixed effects, clustered by radiologist and case}}}\\
\addlinespace[0.25em]
\quad MINQUE & 4.9 & 1.00 & 4.9 & 1.00 & 4.8 & 1.00 & 4.7 & 1.00 \\
\quad CGM & 11.9 & 0.63 & 8.7 & 0.76 & 7.6 & 0.81 & 5.6 & 0.93 \\
\quad DDG & 11.8 & 0.64 & 8.6 & 0.77 & 7.5 & 0.82 & 5.4 & 0.95 \\
\quad CV3 & 1.2 & 1.65 & 2.5 & 1.33 & 3.6 & 1.18 & 4.8 & 1.05 \\
\quad CV3, max-se & 0.2 & 2.46 & 1.1 & 1.71 & 3.4 & 1.19 & 4.6 & 1.07 \\
\midrule
Radiologists & \multicolumn{2}{c@{\hspace{1.6em}}}{1,500} & \multicolumn{2}{c@{\hspace{1.6em}}}{1,000} & \multicolumn{2}{c@{\hspace{1.6em}}}{1,000} & \multicolumn{2}{c}{300}\\
Cases & \multicolumn{2}{c@{\hspace{1.6em}}}{1,000} & \multicolumn{2}{c@{\hspace{1.6em}}}{750} & \multicolumn{2}{c@{\hspace{1.6em}}}{150} & \multicolumn{2}{c}{150}\\
Hospitals (Specification 3) & \multicolumn{2}{c@{\hspace{1.6em}}}{75} & \multicolumn{2}{c@{\hspace{1.6em}}}{50} & \multicolumn{2}{c@{\hspace{1.6em}}}{50} & \multicolumn{2}{c}{15}\\
\bottomrule
\end{tabular}
\begin{tablenotes}[flushleft]\footnotesize
\item Notes. Rej. is the rejection rate, in percent, of the nominal 5 percent test of the true $\beta$. $\hat V/V$ is the average of the variance estimate divided by the true variance of $\hat\beta$. A $k\times m$ panel has about 3,000 reads, with on average $k$ reads per case and $m$ reads per radiologist. In Specification 3, the radiologists are assigned at random to the number of hospitals shown and the cases to 12 months. Each entry is based on 1,000 simulated panels with 1,000 draws of the outcome per panel from model \eqref{eq:cxr-model}. MINQUE, the cluster-robust estimator, CGM \citep{cameron2011robust}, and DDG \citep{davezies2025analytic} use null-imposed residuals and normal critical values. ``Cluster-robust'' is the estimator of \cite{arellano1987computing} with the usual finite-sample factor. The two cluster jackknife rows under Specification 1 use the same variance estimate except for a factor of $(C-1)/C$ applied in the standard jackknife, and differ in the critical value, respectively $t_{C-1}$ or that of \cite{hansen2026jackknife}. CV3 and CV3, max-se are the two-way jackknife estimators of \cite{mackinnon2024jackknife}, with $t_{\min(R,C)-1}$ critical values. $C,R$ indicate the number of cases and radiologists respectively. No estimator produces a nonpositive variance estimate.
\end{tablenotes}
\end{threeparttable}
\end{table}

We compare MINQUE with a set of commonly used variance estimators. For Specification 1, we consider the cluster-robust estimator of \cite{arellano1987computing} with the usual finite-sample correction, and the cluster jackknife, using either the standard critical values \citep{mackinnon2023fast} or the critical values proposed by \cite{hansen2026jackknife}. For Specifications 2 and 3, we consider the two-way cluster-robust estimators of \cite{cameron2011robust} (CGM) and of \cite{davezies2025analytic} (DDG), as well as the two-way cluster jackknife estimators CV3 and CV3-max-se recommended by \cite{mackinnon2024jackknife}. For each specification and each estimator, we compute the average ratio of the variance estimate to the true variance of $\hat\beta$ and the rejection rate of the nominal 5 percent $t$-test of the true value of $\beta$. More details on the implemented estimators and the simulations are reported in Online Appendix~\href{https://www.dropbox.com/scl/fi/twffxpknlomlms08vsiw5/online_appendix.pdf?rlkey=rqwxqtyzb9bitv1swsa94n0ah&dl=0}{OA.3}.

Table~\ref{tab:cxr-size} shows that MINQUE delivers the correct size in all three specifications, even when the panel is extremely unbalanced. Across the twelve panel-specification scenarios, MINQUE-based $t-$test rejects the null at approximately nominal size and is unbiased by construction.\footnote{The slight over-rejection of 5.3\% in Specification 1 row of the $20\times 10$ panel reflects the dependence within radiologists left out by one-way clustering on case rather than bias of the estimator, see Online Appendix~\href{https://www.dropbox.com/scl/fi/twffxpknlomlms08vsiw5/online_appendix.pdf?rlkey=rqwxqtyzb9bitv1swsa94n0ah&dl=0}{OA.3} for more discussion.}  In comparison, the cluster-robust estimators of \cite{arellano1987computing}, \cite{cameron2011robust}, and \cite{davezies2025analytic} tend to underestimate the variance, which causes substantial over-rejection, especially in the sparse panels. The cluster jackknife procedures, on the other hand, can be very conservative. In Specification 1, the jackknife with $t_{C-1}$ critical values almost never rejects in the sparse panels. The correction of  \cite{hansen2026jackknife} removes the conservativeness but is not exact. It overshoots and result in rejection rates between 5.1 and 6.5 percent, over-rejecting slightly.  In Specification 2, the max-se version of CV3 \citep{mackinnon2024jackknife} is substantially conservative, while CV3 itself is close to the nominal size. In Specification 3, both CV3 and its max-se version are substantially conservative in the sparse panels, where they reject at most 2.5 percent of the time. 

\section{Empirical Example}
\label{sec:empirical}\label{subsec:paths}

This application demonstrates the versatility of our approach. The MINQUE estimator is easy to apply and compute in the presence of an arbitrary set of controls and dependence structure $\mathcal{T}$. We consider the setting of \cite{sorrenti2025causal}, where the parameter of interest is the treatment effect of an education program. \cite{sorrenti2025causal} evaluate PATHS, a classroom program that teaches socio-emotional skills to primary school children, in a randomized experiment in Zurich. The sample contains 56 schools, grouped into 14 strata of four schools based on size and district. Within each stratum, two schools were randomly assigned to PATHS, while the remaining two served as controls. The program ran for one school year for second-grade students, and the paper studies its effects on students' longer-term educational outcomes. The three outcomes of interest are (i) attending an academic-track secondary school at age 13, (ii) completing academic high school by age 20, and (iii) being enrolled in or having graduated from university by age 24. For these three outcomes, the estimation samples contain 1,011, 837, and 815 children, respectively. The median school contributes roughly 14 students to the sample.

The paper estimates
\begin{equation}
y_{is}=\beta\,\mathrm{PATHS}_s+\gamma'Z_i+\alpha_{q(s)}+e_{is},
\end{equation}
where $i$ indexes children, $s$ schools, and $q(s)$ the stratum of school $s$. $\mathrm{PATHS}_s$ is the treatment indicator. $\alpha_q$ denotes the 14 stratum fixed effects, and $Z_i$ contains 57 additional controls, including the child's demographics, household characteristics, and baseline measures of socio-emotional skills. In our notation, we let $W$ include all 71 regressors as controls. Correspondingly, the partialling-out projection $M$ mixes observations across different clusters, raising the question of how clustered standard errors should be calculated.

The paper clusters standard errors at the school level, so we also let $\mathcal T$ be the set of pairs of children who attend the same school. For the three estimation samples, the set $\mathcal T$ contains 22,175, 15,679, and 14,803 ordered pairs of children, respectively. It is worth emphasizing that we do not compute the inverse of the matrix $G$, which has dimensions $|\mathcal{T}|\times |\mathcal{T}|$ and would be numerically demanding. Instead, we use conjugate gradients as described in Section~\ref{subsec:computation}.

\begin{table}[htbp]
\centering
\begin{threeparttable}
\caption{Treatment effects and standard errors in \cite{sorrenti2025causal}}
\label{tab:paths}
\begin{tabular}{@{}l@{\hspace{1.5em}}ccc@{}}
\toprule
 & (1) & (2) & (3)\\
 & Initial tracking & Academic & University\\
 & into academic & high school & enrolment or\\
 & high school & completion & graduation\\
\midrule
\multicolumn{4}{@{}l}{\textit{Original}}\\
\quad PATHS treatment, $\hat\beta$ & 0.044 & 0.071 & 0.065\\
\quad Standard error & 0.020 & 0.021 & 0.022\\
\quad $p$-value, $t$-test & 0.028 & 0.001 & 0.003\\
\quad $p$-value, randomization inference & 0.054 & 0.016 & 0.027\\
\addlinespace[0.6em]
\multicolumn{4}{@{}l}{\textit{MINQUE}}\\
\quad Standard error & 0.024 & 0.028 & 0.029\\
\quad $p$-value, $t$-test & 0.062 & 0.010 & 0.025\\
\midrule
Sample size (\# of Children) & 1,011 & 837 & 815\\
\bottomrule
\end{tabular}
\begin{tablenotes}[flushleft]\footnotesize
\item Notes. Outcomes, samples and estimates as in Table 4 of \cite{sorrenti2025causal}. Each sample has 56 school clusters in 14 strata of four schools. The rows under ``Original'' are as reported in the paper. Its standard errors are clustered by school and computed with Stata's small-sample factor (CR1), and all $p$-values are for the test of $\beta=0$. ``MINQUE'' indicates the null-imposed MINQUE estimator. 
\end{tablenotes}
\end{threeparttable}
\end{table}

Table~\ref{tab:paths} compares the paper's standard errors with MINQUE. We first report the estimated treatment effects for all three outcomes and the original standard errors, which we are able to replicate exactly. We find that the paper's standard errors are roughly 75 to 85 percent of the corresponding MINQUE standard errors. Using MINQUE standard errors, the treatment effect on entering academic high school is no longer significant at the 5 percent level, as its p-value rises from 0.028 to 0.062. The two longer-run effects remain significant at the 5 percent level, but no longer at the 1 percent level. \cite{sorrenti2025causal} reported the usual clustered standard errors but also the results based on randomization inference. We  note that the p-values based on MINQUE standard errors are much closer to the randomization-inference p-values reported in the paper, whereas the p-values based on the paper's one-way clustered standard errors are substantially smaller.

\bibliographystyle{chicago}
\bibliography{literature.bib}
\appendix

\section{Proofs}

\begin{proof}[ Proof of Theorem~\ref{thm:main}] Let us denote $d=S \operatorname{vec}(\omega \omega')$. The infeasible estimator $\hat V_0=e'\tilde \Omega e$ with $\operatorname{vec}(\tilde \Omega)=d$. As  derived in Section \ref{subsec: analytic},  $\hat V=e'\Omega e$ with 
$\operatorname{vec}(\Omega)=(M\otimes M)S'G^+d$.  Thus,
$
 \hat V-\hat V_0=e'(\Omega-\tilde\Omega)e
 $ and matrix $\Omega-\tilde\Omega$ has zeros at $(\ell,\tilde\ell)\in \mathcal{T}$ by restriction (B).
Using Assumption~\ref{ass:mom}(ii), 
\[
 \Var(\hat V-\hat V_0)\le C\norm{\Omega-\tilde\Omega}_F^2
 =C (\|\Omega\|_F^2-\|\tilde\Omega\|_F^2).
\]
The last equality follows because the only nonzero elements of $\tilde\Omega$ correspond to $(\ell,\tilde\ell)\in\mathcal T$, while $\Omega-\tilde\Omega$ is zero on those entries. Thus, $\|\Omega\|_F^2=\|\tilde\Omega\|_F^2+\|\Omega-\tilde\Omega\|_F^2$.

Since $d$ lies in the range of \(S(M\otimes M)\), by Assumption~\ref{ass:gap}
\[
 \norm{\Omega}_F^2=d'G^+d\le\eta^{-1}\norm d^2
 =\eta^{-1}\norm{\tilde\Omega}_F^2.
\]
Finally, by Assumption~\ref{ass:mom}(i)  $V\ge c\omega'\omega$, while $\|d\|^2=\sum_{(\ell,\tilde\ell)\in\mathcal{T}}\omega_\ell^2\omega_{\tilde\ell}^2$. Put everything together, 
\begin{equation}
      \frac{\Var(\hat V-\hat V_0)}{V^2}
 \le\frac C{c^2}\left(\frac1\eta-1\right)\frac{\norm{d}^2}{(\omega'\omega)^2}
 =\frac C{c^2}\left(\frac1\eta-1\right))\frac{\sum_{(\ell,\tilde\ell)\in\mathcal{T}}\omega_\ell^2\omega_{\tilde\ell}^2}{(\omega'\omega)^2}
 \longrightarrow0.
\end{equation}
The last step used Assumption \ref{ass:weights}. Therefore, $(\hat V-\hat V_0)/V\to_{L^2}0$.
\end{proof}

\begin{proof}[Proof of Theorem~\ref{thm: independent}]
Recall that $G=M\circ M$, i.e., $G_{\ell\tilde\ell}=M_{\ell\tilde\ell}^2$. Fix some observation $\ell_0$ and let $H=H(\ell_0)$ be $3\times3$  balanced sub-panel of observations containing $\ell_0$.  Consider $M_H$, the projecting off two way fixed  matrix
formed by the observations in $H$ alone, extended to $n\times n$ by
filling in zeros. By the balanced-panel formula for two-way fixed effect projection, with dimensions $(3,3)$,
$[M_H]_{\ell\ell}=\frac49$ for $\ell\in H$ and $ \lambda_{\min}\big([M_H\circ M_H]_{\ell,\tilde\ell\in H}\big)
 =\frac19 $.  
Also, we have $MM_H=M_HM=M_H$. So $(M-M_H)^2=M-M_H\succeq0$, and since  $\ell_0\in H$ we have $M_{\ell_0\ell_0}\geq [M_H]_{\ell_0\ell_0}=\frac49$.  Also  by the Schur product theorem,  the Hadamard product of two positive semidefinite matrices
is still positive semidefinite. Thus,
\[
 M\circ M-M_H\circ M_H=(M+M_H)\circ(M-M_H)\succeq0; ~~~ G\succeq  M_H\circ M_H.
\]
Thus, if $n\times 1$ vector $v$ has  zero in all indexes outside of $H$,
\begin{equation}\label{eq:ind-within-block}
 v'Gv\ge v'(M_H\circ M_H)v\ge\frac19\norm v^2 .
\end{equation}
Notice that since $(M-M_H)^2=M-M_H$, matrix $M-M_H$ is a projection and the diagonal entry of a symmetric
projection equals the sum of squared entries in its row,
\begin{align}\notag
 M_{\ell_0\ell_0}-\frac49= M_{\ell_0\ell_0}-[M_H]_{\ell_0\ell_0}
 =\sum_\ell\big(M_{\ell_0\ell}-[M_H]_{\ell_0\ell}\big)^2
 \geq\\ \geq (M_{\ell_0\ell_0}-\frac49)^2+\sum_{\ell\notin H}M_{\ell_0\ell}^2
  =(M_{\ell_0\ell_0}-\frac49)^2+\sum_{\ell\notin H}G_{\ell_0\ell},\label{eq:ind-outside-block}
\end{align}
we used that $M_H$ is zero outside $H$. Because $M_{\ell_0\ell_0}=\sum_\ell M_{\ell_0\ell}^2
=M_{\ell_0\ell_0}^2+\sum_{\ell\neq\ell_0}G_{\ell_0\ell}$, we have  
$$\sum_{\substack{\ell\in H\\\ell\ne\ell_0}}G_{\ell_0\ell}=M_{\ell_0\ell_0}-M_{\ell_0\ell_0}^2-\sum_{\ell\notin H}G_{\ell_0\ell}.
$$
Thus using the last inequality and \eqref{eq:ind-outside-block}
\begin{align}\label{eq:ind-row-bound-p}
\frac12G_{\ell_0\ell_0}
 -\frac12\sum_{\substack{\ell\in H\\\ell\ne\ell_0}}G_{\ell_0\ell}
 -\sum_{\ell\notin H}G_{\ell_0\ell}=M_{\ell_0\ell_0}^2-\frac12M_{\ell_0\ell_0}
 -\frac12\sum_{\ell\notin H}G_{\ell_0\ell}\\
\ge M_{\ell_0\ell_0}^2-\frac12M_{\ell_0\ell_0}
 -\frac12\Big[M_{\ell_0\ell_0}-\frac49
              -\Big(M_{\ell_0\ell_0}-\frac49\Big)^2\Big]\\
 \quad=-\frac1{36}
 +\Big(M_{\ell_0\ell_0}-\frac12\Big)^2
 +\frac12\Big(M_{\ell_0\ell_0}-\frac49\Big)^2\ge-\frac1{36}+\frac1{972}.
\end{align}
The last inequality holds because the sum of the two squares is smallest
at $M_{\ell_0\ell_0}=13/27$, where it equals $1/972$.

Now take $\lambda=\lambda_{\min}^+(G)$ and let $z$ be a corresponding $n\times 1$
eigenvector.  Without loss of generality, rescale $z$ and choose $\ell_0^*$ so that
$z_{\ell_0^*}=1$ is the maximum entry and $|z_\ell|\le1$ for all
$\ell$. Then choose a block $H$ that contains $\ell_0$. Let
$y_\ell=z_\ell$ for $\ell\notin H$. For $\ell\in H$, let $y_\ell$ be
equal to $z_\ell$ if $|z_\ell|\le\frac12$, and otherwise let
$y_\ell=\frac12$ when $z_\ell>\frac12$ and $y_\ell=-\frac12$ when
$z_\ell<-\frac12$. This means that the only entries where $y$ does
not agree with $z$ are in the block $H$ where $z_\ell$ is large, and
there $y_\ell$ has absolute value $\frac12$ and the sign of $z_\ell$.
Let $x=z-y$, so $x$ is zero outside of $H$. By construction
$x_{\ell_0}=\frac12$ and $|x_\ell|\le\frac12$ for all $\ell$. Also, $x_\ell y_\ell=\frac12|x_\ell|$ for all
$\ell$, so $x'z=\norm x^2+\frac12\sum_{\ell\in H}|x_\ell|$.
\[
 \lambda\,x'z=x'Gz=x'Gx+x'Gy\ge\frac19\norm x^2+x'Gy,
\]
Since all entries of $G$ are nonnegative,
$|y_\ell|\le\frac12$ for $\ell\in H$ and $|y_\ell|\le1$ for
$\ell\notin H$,
\begin{align*}
 x'Gy
 =\sum_{\ell_0\in H}x_{\ell_0}\Big(G_{\ell_0\ell_0}y_{\ell_0}
   +\sum_{\substack{\ell\in H\\\ell\ne\ell_0}}G_{\ell_0\ell}y_\ell
   +\sum_{\ell\notin H}G_{\ell_0\ell}y_\ell\Big)
 \ge \\ \ge\sum_{\ell_0\in H}|x_{\ell_0}|\Big(\frac12G_{\ell_0\ell_0}
   -\frac12\sum_{\substack{\ell\in H\\ \ell\ne\ell_0}} G_{\ell\ell_0}
   -\sum_{\ell\notin H}G_{\ell_0\ell}\Big)
 \ge\Big(-\frac1{36}+\frac1{972}\Big)\sum_{\ell_0\in H}|x_{\ell_0}|.
\end{align*}
So now we
have
\begin{equation}\label{eq:ind-large-entries-p}
 \lambda\,x'z\ge\frac19\Big(\sum_{\ell\in H}x_\ell^2
 -\frac14\sum_{\ell\in H}|x_\ell|\Big)
 +\frac1{972}\sum_{\ell\in H}|x_\ell| .
\end{equation}
There are at most nine non-zero entries of $x$ and
$x_{\ell_0}=\frac12$.  
\[
 \sum_{\ell\in H}x_\ell^2-\frac14\sum_{\ell\in H}|x_\ell|
 =\frac{1}{8} + \sum_{\ell\in H\setminus\{\ell_0\}}\big(x_\ell^2-\frac14|x_\ell|\big) =\sum_{\ell\in H\setminus\{\ell_0\}}
   \Big(|x_\ell|-\frac18\Big)^2\ge0.
\]
Thus $ \lambda\,x'z\ge\frac1{972}\sum_{\tau\in H}|x_\tau|$.
On the left, non-zero $x_\ell$ has the sign of $z_\ell$ and $|z_\ell|\le1$, so
$0<x'z\le\sum_{\ell\in H}|x_\ell|$. Hence
$\lambda\ge1/972$.

\end{proof}

\begin{proof}[Proof of Theorem~\ref{thm: one way cluster}] The statement we prove here is that when $M$ is two-way fixed effect annihilator and assumptions of Theorem~\ref{thm: one way cluster}  hold, then for any $|\mathcal{T}|\times 1$ vector $x$ satisfying the averaging property $\sum_tx_{it,is}=0$ and $\sum_sx_{it,is}=0$, we have
$
x'Gx\ \geq\ \frac{1}{3}\,\|x\|^2 .
$

Define a $n\times n$ matrix $X$ with $X_{(it),(js)}=x_{it,js}$ and zeros in all other entries. By the definition of matrix $G$ we have $x'Gx=\|MXM\|_F^2$. Let $P=I-M$. Notice that  $\langle MA,PA\rangle_F=\tr(A'MPA)=0$ for any matrix $A$. Thus  (i) $\|A\|_F^2=\|MA\|_F^2+\|A-MA\|_F^2$ and $\|A\|_F^2=\|AM\|_F^2+\|A-AM\|_F^2$. This in its part implies (ii) $\|MA\|_F\leq\|A\|_F$.  Using these facts we get
$$
x'Gx=\|MXM\|_F^2\ \geq\ \|X\|_F^2-\|X-MX\|_F^2-\|X-XM\|_F^2 .
$$ 

Now we let $w^{(is)}: w_{jt} = (x_{jt,is})_{(jt)}\in \mathbb R^n$ denote the column of $X$ with the second index frozen at $(is)$. Then by fact (i) applied column-wise, we have $\|X-MX\|^2=\sum_{(is)}\big(\|w^{(is)}\|^2-\|Mw^{(is)}\|^2\big)$. Since $w^{(is)}$ comes from zero-padding the off-cluster entries, $w$ is only nonzero on observations of unit $i$, and also  $\sum_{t\in T_i}w_{it}^{(is)}=\sum_{t}x_{it,is}=0$.

Let us prove that, for any $w$ supported on the observations of unit $i$ with $\sum_{t\in T_i}w_{it}=0$, we have $\|Mw\|^2\geq\frac23\|w\|^2$. Define $c =Pw$. Since $P$ is the projection onto two-way fixed effects, thus  $c_{jt}=\alpha_j+\mu_t$ for some sequences $\alpha_j$ and $\mu_t$ and $\|w-c\|^2=\|Mw\|^2$.

For any set $S$ of periods, define $\bar\mu_S=\frac{1}{|S|}\sum_{t\in S}\mu_t$, and $\bar\mu_j=\frac{1}{T_j}\sum_{t\in T_j}\mu_t$. Notice that
$$
\sum_{t,s\in S}(\mu_t-\mu_s)^2=2|S|\sum_{t\in S}\mu_t^2-2\Big(\sum_{t\in S}\mu_t\Big)^{\!2}=2|S|\sum_{t\in S}(\mu_t-\bar\mu_S)^2 .
$$
Fix $j\neq i$ and let $S_j:=T_i\cap T_j$,  define $D_j(\mu)=\sum_{t\in T_j}(\mu_t-\bar\mu_j)^2$. We have 
$$
D_j(\mu)=\sum_{t\in T_j}(\mu_t-\bar\mu_j)^2\ \geq\ \sum_{t\in S_j}(\mu_t-\bar\mu_{S_j})^2\ =\ \frac{1}{2|S_j|}\sum_{t,s\in S_j}(\mu_t-\mu_s)^2\ \geq\ \frac{1}{2T_i}\sum_{t,s\in S_j}(\mu_t-\mu_s)^2 .
$$
We sum up the last inequality over $j\neq i$ and notice that in the right hand side each ordered pair $(t,s)\in T_i$ with $t\neq s$ is counted at least twice  by the condition of the Theorem as we have at least two units $j,k\neq i$ such that $t,s\in S_j$ and $t,s\in S_k$. So we have 
$$
\sum_{j\neq i}D_j(\mu) \geq\ \frac{2}{2T_i}\sum_{t,s\in T_i}(\mu_t-\mu_s)^2\ =\ 2\sum_{t\in T_i}(\mu_t-\bar\mu_i)^2=2D_i(\mu) ,
$$
We use this last inequality to bound the norm of $c_{jt}=\alpha_j+\mu_t$,
$$
\|c\|^2=\sum_j\sum_{t\in T_j}(\alpha_j+\mu_t)^2\ \geq\ \sum_j\min_a\sum_{t\in T_j}(a+\mu_t)^2\ =\ \sum_jD_j(\mu)\ge 3D_i(\mu) .
$$
Also, since $\sum_tw_{it}=0$, we have
$$
\langle w,c\rangle=\sum_{t\in T_i}w_{it}(\alpha_i+\mu_t)=\sum_{t\in T_i}w_{it}(\mu_t-\bar\mu_i)\ \leq\ \|w\|\sqrt{D_i(\mu)} .
$$
Finally, writing $d=\sqrt{D_i(\mu)}$,
$$
\|w-c\|^2=\|w\|^2-2\langle w,c\rangle+\|c\|^2\ \geq\ \|w\|^2-2\|w\|d+3d^2\ =\ \frac23\|w\|^2+3\Big(d-\frac{\|w\|}{3}\Big)^{\!2}\ \geq\ \frac23\|w\|^2.
$$
Thus, we have $\|Mw\|^2\geq\frac23\|w\|^2$, and
 $\|w^{(is)}\|^2-\|Mw^{(is)}\|^2\leq \frac{1}{3}\|w^{(is)}\|^2$. Repeat the argument  row-wise and get $\|X-XM\|^2=\sum_{(it)}\big(\|w^{(it)}\|^2-\|Mw^{(it)}\|^2\big)$. Put everything together, 
\[\begin{split}
    x'Gx&\geq \|x\|^2 - \sum_{(is)}\big(\|w^{(is)}\|^2-\|Mw^{(is)}\|^2\big) - \sum_{(it)}\big(\|w^{(it)}\|^2-\|Mw^{(it)}\|^2\big) \\
    &\geq \|x\|^2 - \sum_{(is)}\frac{1}{3}\|w^{(is)}\|^2- \sum_{(it)}\frac{1}{3}\|w^{(it)}\|^2 = \frac{1}{3}\|x\|^2.
\end{split}\]
\end{proof}

\begin{proof}[Proof of Theorem~\ref{thm:clt} and Lemma~\ref{lem:oracle-twoway}]
   The proof of CLT has three steps. First we  split
\[
 S=\sum_iA_i+\sum_tZ_t,\qquad
 A_i=\sum_{t\in T_i}\w_{it}a_{it},\qquad
 Z_t=\sum_{i\in N_t}\w_{it}(e_{it}-a_{it}),
\]
and check the Lindeberg conditions for both sums. Second, define $\bnu=(\nu_i)_{i\le N}$ and show that the conditional
variance $V_{\bnu}=\Var(S\mid\bnu)=\sum_t\E[Z_t^2\mid\bnu]$ concentrates, i.e., $\Var(V_{\bnu})/V^2\to0$. Third, given $\bnu$ we compare
$\sum_tZ_t/\sqrt V$ with a normal variable of variance $V_{\bnu}/V$, and then because $\Var(V_{\bnu})/V^2\to0$, we replace 
$V_{\bnu}$ by $\E V_{\bnu}$. Finally, put them together, we show 
the characteristic function of $S/\sqrt V$ converges to $e^{-s^2/2}$. A fourth step proves Lemma~\ref{lem:oracle-twoway}.

Throughout, $K$ are constants depending only on $c,\rho,C_4$.

\paragraph{Step 1.} Variables $A_i$ (unconditionally) and $Z_t$ (conditionally on  $\bnu$) are
independent and centered. Hence
\begin{equation}\label{eq:split}
 S=\sum_iA_i+\sum_tZ_t,\qquad
 V_{\bnu}=\sum_t\E[Z_t^2\mid\bnu],\qquad
 V=\sum_i\E A_i^2+\E V_{\bnu}.
\end{equation}
Using inequalities $\E[\E[X|\nu]^4]\le \E[\E[X^4|\nu]]\le \E[X^4]$, and $(x-y)^4\le8(x^4+y^4)$, we have

\[
 \E A_i^4\le\E\Big(\sum_{t\in T_i}\w_{it}e_{it}\Big)^4,\qquad
 \E Z_t^4\le16\,\E\Big(\sum_{i\in N_t}\w_{it}e_{it}\Big)^4.
\]
Lemma~\href{https://www.dropbox.com/scl/fi/twffxpknlomlms08vsiw5/online_appendix.pdf?rlkey=rqwxqtyzb9bitv1swsa94n0ah&dl=0}{OA.3} in the Online Appendix gives $\E A_i^4\le K_1B_{ii}^2$ and
$\E Z_t^4\le16K_1C_{tt}^2$. Since 
$\sum_iB_{ii}^2+\sum_tC_{tt}^2\le2\norm B_F^2$ and $V\geq c\tr(B)$, we have
\begin{equation}\label{eq:fourth}
 \frac{\sum_i\E A_i^4+\sum_t\E Z_t^4}{V^2}
 \le\frac{16K_1}{c^2}\cdot\frac{\sum_iB_{ii}^2+\sum_tC_{tt}^2}{(\tr (B))^2}
 \le\frac{32K_1}{c^2\,\eff(B)}\to 0 .
\end{equation}

\paragraph{Step 2.}
We next show that $\Var(V_{\bnu})/V^2\to0$. Recall that
$e-a=b+q+\varepsilon$, and
\begin{equation}\label{eq:expansion}
\begin{aligned}
 V_{\bnu}={}&\underbrace{\sum_t\E\Big(\sum_{i\in N_t}\w_{it}b_{it}\Big)^2}_{\text{(I)}}
 +\underbrace{\sum_i\sum_{t\in T_i}\w_{it}^2\,
   \E[q_{it}^2+\varepsilon_{it}^2\mid\nu_i]}_{\text{(II)}}\\
 &+\underbrace{2\sum_i\sum_{t\in T_i}\w_{it}\,
   \E\Big[q_{it}\sum_{j\in N_t}\w_{jt}b_{jt}\,\Big|\,\nu_i\Big]}_{\text{(III)}}
 +\underbrace{2\sum_{i<j}\sum_{t\in T_i\cap T_j}\w_{it}\w_{jt}\,
   \E[q_{it}q_{jt}\mid\nu_i,\nu_j]}_{\text{(IV)}}.
\end{aligned}
\end{equation}
Term (I) is nonrandom. Since conditional on
$\tau_t$, the $q_{it}$ are independent across $i$ and centered, terms (III) and (IV) have mean zero. Hence
\begin{equation}\label{eq:EVnu}
 \E V_{\bnu}=\text{(I)}+\E[\text{(II)}]\le V.
\end{equation}
Conditional Jensen gives $\E q_{it}^4\le81C_4$ and
$\E\varepsilon_{it}^4\le16C_4$, so, given independence across $i$, we have
\[
 \Var(\text{II})
 \le\sum_i\E\Big(\sum_{t\in T_i}\w_{it}^2
      \E[q_{it}^2+\varepsilon_{it}^2\mid\nu_i]\Big)^2
 \le K\sum_iB_{ii}^2.
\]

For terms (III) and (IV), we use the following consequence of
Assumption~\ref{ass:interaction}. For every $\epsilon>0$ and any
$f_t=f_t(\tau_t)$ with $\sum_t\E f_t^2<\infty$ and $\lambda_{\max}(\Gamma\Gamma')=\lambda_\omega$,
\begin{equation}\label{eq:direction}
 \sum_i\E\Big(\sum_{t\in T_i}\w_{it}\E[q_{it}f_t\mid\nu_i]\Big)^2\le2(\Lambda_\epsilon^2\lambda_\omega+\epsilon^2\|\omega\|^2)\sum_t\E f_t^2.
\end{equation}
To see this, write $q_{it}=\alpha_i'\gamma_t+r_{it}$ with
$\E r_{it}^2\le\epsilon^2$. For the factor part,

\begin{align*}
 \sum_i\E\Big(\alpha_i'\sum_{t\in T_i}\w_{it}\E[\gamma_tf_t]\Big)^2
 &\le\Lambda_\epsilon\sum_i
       \Big\|\sum_{t\in T_i}\w_{it}\E[\gamma_tf_t]\Big\|^2\\
 &\le\Lambda_\epsilon\lambda_\omega\sum_t\|\E[\gamma_tf_t]\|^2
 \le\Lambda_\epsilon^2\lambda_\omega\sum_t\E f_t^2.
\end{align*}
Here we used Assumption~\ref{ass:interaction}  and Cauchy--Schwarz inequality. For the remainder $r_{it}(\nu_i,\tau_t)$, we have
\begin{align*}
 \sum_i\E\Big(\sum_{t\in T_i}\w_{it}\E[r_{it}f_t\mid\nu_i]\Big)^2
 &\le\sum_i\Big(\sum_{t\in T_i}\w_{it}^2\E r_{it}^2\Big)       \sum_{t\in T_i}\E f_t^2\le\epsilon^2\|\w\|^2\sum_t\E f_t^2.
\end{align*}
Combining the two bounds with $(x+y)^2\le2x^2+2y^2$ gives
\eqref{eq:direction}.

In term (III) we apply \eqref{eq:direction} with
$f_t=\sum_{j\in N_t}\w_{jt}b_{jt}$ and obtain
\begin{align*}
 \Var(\text{III}) &=4\sum_i\E\Big(\sum_{t\in T_i}\w_{it}     \E\Big[q_{it}\sum_{j\in N_t}\w_{jt}b_{jt}\,\Big|\,\nu_i\Big]\Big)^2\\ &\le8(\Lambda_\epsilon^2\lambda_\omega+\epsilon^2\|\w\|^2)
      \sum_t\E\Big(\sum_{j\in N_t}\w_{jt}b_{jt}\Big)^2
=8(\Lambda_\epsilon^2\lambda_\omega+\epsilon^2\|\w\|^2)\,\text{(I)}\le8(\Lambda_\epsilon^2\lambda_\omega+\epsilon^2\|\w\|^2)V.
\end{align*}

Finally consider term (IV). The contribution from pair $(i,j)$ depends only
on $(\nu_i,\nu_j)$ and has mean zero conditional on either shock. For example,
for $t\in T_i\cap T_j$, $\E\Big[\E[q_{it}q_{jt}\mid\nu_i,\nu_j]\,\Big|\,\nu_i\Big] =\E\Big[q_{it}\E[q_{jt}\mid\tau_t]\,\Big|\,\nu_i\Big]=0$. 
For pairs $(i,j)$ and
$(i,k)$ with $j\ne k$, conditioning on $\nu_i$ leaves independent shocks
$\nu_j,\nu_k$ and both contributions have conditional mean zero, so their
covariance is also zero. Thus only identical unordered pairs can contribute to the variance. Fix $j$ and condition on $\nu_j$. We can apply \eqref{eq:direction} over $i\ne j$ with $f_t=\w_{jt}q_{jt}(\nu_j,\tau_t)$ for $t\in T_j$ and $f_t=0$ otherwise. Taking expectations and summing over $j$, which counts each pair twice,
\begin{align*}
 \Var(\text{IV}) &=2\sum_j\sum_{i\ne j}\E\Big(     \sum_{t\in T_i\cap T_j}\w_{it}\w_{jt}     \E[q_{it}q_{jt}\mid\nu_i,\nu_j]\Big)^2\\ &\le4(\Lambda_\epsilon^2\lambda_\omega+\epsilon^2\|\w\|^2)      \sum_{(j,t)\in O}\w_{jt}^2\E q_{jt}^2 \le4(\Lambda_\epsilon^2\lambda_\omega+\epsilon^2\|\w\|^2)V,
\end{align*}
where the last inequality follows from \eqref{eq:EVnu}. Since $\Var(X+Y+Z)\le3\{\Var(X)+\Var(Y)+\Var(Z)\}$, the variance bounds for terms (II), (III), and (IV) give
\[
 \Var(V_{\bnu})\le3K\sum_iB_{ii}^2
 +36(\Lambda_\epsilon^2\lambda_\omega+\epsilon^2\|\w\|^2)V.
\]
Dividing by $V^2$ and using $V\ge c\|\w\|^2$, and inequalities about effective rank
$\sum_iB_{ii}^2\le \|\w\|^4/\eff(B)$, and $\lambda_\omega\le\norm B_F=\|\w\|^2\eff(B)^{-1/2}$, we have
\begin{equation}\label{eq:stabilization}
 \frac{\Var(V_{\bnu})}{V^2}
 \le K\big\{\eff(B)^{-1}+\Lambda_\epsilon^2\eff(B)^{-1/2}+\epsilon^2\big\}.
\end{equation}
By Assumption~\ref{ass:weights-two way}, the first two terms tend to zero for every fixed $\epsilon>0$. Letting $\epsilon\to0$ after $n\to\infty$ proves $\Var(V_{\bnu})/V^2\to0$.

\paragraph{Step 3. } We use that for a characteristic function of a sum of centered independent random variables $\sum_k Y_k$ we have
\[
 \Big|\E e^{\mathrm is\sum_kY_k}-e^{-s^2\sum_k\E Y_k^2/2}\Big|
 \le\abs s^3\sum_k\E\abs{Y_k}^3.
\]
In our case, we want to show that $S/\sqrt V$ converges in distribution to $N(0,1)$,
so we need to show that $\E e^{\mathrm isS/\sqrt V}$ converges to $ e^{-s^2/2}$ for every fixed real $s$.
We first condition on $\bnu$ and apply the Lindeberg comparison to
$Z_t/\sqrt V$ inside the conditional expectation. Given $\bnu$, the
outer factor $e^{\mathrm is\sum_iA_i/\sqrt V}$ is fixed and has absolute
value one. 
\begin{align*}
 \Big|\E e^{\mathrm isS/\sqrt V}-e^{-s^2/2}\Big|
 &=\Big|\E\Big[e^{\mathrm is\sum_iA_i/\sqrt V}
     \E\big[e^{\mathrm is\sum_tZ_t/\sqrt V}\mid\bnu\big]\Big]
     -e^{-s^2/2}\Big|\\
 &\le\Big|\E\exp\Big(\frac{\mathrm is\sum_iA_i}{\sqrt V}
                       -\frac{s^2V_{\bnu}}{2V}\Big)-e^{-s^2/2}\Big|
     +\frac{\abs s^3}{V^{3/2}}\sum_t\E\abs{Z_t}^3.
\end{align*}
Next we replace $V_{\bnu}$ by $\E V_{\bnu}$. Since $e^{-x}$ is Lipschitz
with constant one on $x\ge0$, this costs at most
$s^2\E\abs{V_{\bnu}-\E V_{\bnu}}/(2V)
\le s^2\sqrt{\Var(V_{\bnu})}/(2V)$.
\begin{align*}
 \Big|\E e^{\mathrm isS/\sqrt V}-e^{-s^2/2}\Big|
 &\le\Big|e^{-s^2\E V_{\bnu}/(2V)}
          \E e^{\mathrm is\sum_iA_i/\sqrt V}-e^{-s^2/2}\Big|\\
 &\quad+\frac{\abs s^3}{V^{3/2}}\sum_t\E\abs{Z_t}^3
       +\frac{s^2}{2V}\sqrt{\Var(V_{\bnu})}.
\end{align*}

Finally we apply the Lindeberg comparison to the independent $A_i/\sqrt V$.
This replaces $\E e^{\mathrm is\sum_iA_i/\sqrt V}$ by
$e^{-s^2\sum_i\E A_i^2/(2V)}$, with an error at most
$\abs s^3\sum_i\E\abs{A_i}^3/V^{3/2}$. The factor
$e^{-s^2\E V_{\bnu}/(2V)}\le1$ cannot increase this error.
The two normal variances add to $V$ by \eqref{eq:split}, so
\begin{align*}
 \Big|\E e^{\mathrm isS/\sqrt V}-e^{-s^2/2}\Big|
 &\le\underbrace{\Big|e^{-s^2(\E V_{\bnu}+\sum_i\E A_i^2)/(2V)}
                         -e^{-s^2/2}\Big|}_{=0}+\abs s^3\frac{\sum_i\E\abs{A_i}^3+\sum_t\E\abs{Z_t}^3}{V^{3/2}}
       +\frac{s^2}{2V}\sqrt{\Var(V_{\bnu})}\\
 &\le\frac{\abs s^3}{V^{3/2}}
       \sqrt{\underbrace{\Big(\sum_i\E A_i^2+\sum_t\E Z_t^2\Big)}_{=V}
             \Big(\sum_i\E A_i^4+\sum_t\E Z_t^4\Big)}
       +\frac{s^2}{2V}\sqrt{\Var(V_{\bnu})}\\
 &\le K\abs s^3\eff(B)^{-1/2}
       +\frac{s^2}{2V}\sqrt{\Var(V_{\bnu})}\to 0.
\end{align*}
Here Cauchy--Schwarz gives
$\E\abs{A_i}^3\le(\E A_i^2\E A_i^4)^{1/2}$, and similarly for $Z_t$.

\paragraph{Step 4.} We now prove Lemma~\ref{lem:oracle-twoway}. Recall that $\E\hat V_0=V$, so it is enough to show that $\Var(\hat V_0)/V^2\to0$. A pair of observations belongs to $\cT$ when the two observations share a unit or share a period, and the pairs $(\ell,\ell)$ do both. Thus,
\[
 \hat V_0=R_1+R_2-R_3,\qquad
 R_1=\sum_iU_i^2,\quad R_2=\sum_tP_t^2,\quad R_3=\sum_{(i,t)\in\mathcal O}\w_{it}^2e_{it}^2,
\]
where $U_i=\sum_{t\in T_i}\w_{it}e_{it}$ is the sum over unit $i$ and $P_t=\sum_{i\in N_t}\w_{it}e_{it}$ is the sum over period $t$. We bound the variance of each of the three terms.

If two observations share neither a unit nor a period, their squared errors are independent. For the remaining pairs, we have $\abs{\Cov(e_{it}^2,e_{js}^2)}\le C$ by Assumption~\ref{ass:dep}(a). Thus,
\[
 \Var(R_3)\le C\sum_{((i,t),(j,s))\in\cT}\w_{it}^2\w_{js}^2\le C\Big(\sum_iB_{ii}^2+\sum_tC_{tt}^2\Big).
\]

Next consider $R_1$, and let $\btau=(\tau_t)_{t\le T}$. Given $\btau$, the unit sums $U_i$ are independent across $i$, because $U_i$ depends only on $\btau$ and on the shocks $\nu_i$ and $(\eta_{it})_{t\in T_i}$ of unit $i$. By Lemma~\href{https://www.dropbox.com/scl/fi/twffxpknlomlms08vsiw5/online_appendix.pdf?rlkey=rqwxqtyzb9bitv1swsa94n0ah&dl=0}{OA.3} we have $\E[\Var(R_1\mid\btau)]\le\sum_i\E U_i^4\le K_1\sum_iB_{ii}^2$. Notice that $\E[U_i\mid\btau]=\sum_{t\in T_i}\w_{it}b_{it}$ and $S=\sum_iU_i$, so $\Var(S\mid\btau)=\sum_i\big\{\E[U_i^2\mid\btau]-\big(\sum_{t\in T_i}\w_{it}b_{it}\big)^2\big\}$. Thus, $\E[R_1\mid\btau]=\Var(S\mid\btau)+W$ with $W=\sum_i\big(\sum_{t\in T_i}\w_{it}b_{it}\big)^2$, and by the law of total variance we have
\begin{equation}\label{eq:oracle-R1}
 \Var(R_1)\le K_1\sum_iB_{ii}^2+2\Var\big(\Var(S\mid\btau)\big)+2\Var(W).
\end{equation}
To bound $\Var(W)$, we collect the terms of $W$ by periods and write $W=W_1+W_2$, where
\[
 W_1=\sum_t\sum_{i\in N_t}\w_{it}^2b_{it}^2,\qquad
 W_2=\sum_{t\ne s}\ \sum_{i\in N_t\cap N_s}\w_{it}\w_{is}b_{it}b_{is}.
\]
The vectors $b_t=(b_{it})_{i\in N_t}$ are functions of $\tau_t$ alone, so they are independent across $t$ and centered. Thus, the summands of $W_1$ are independent across $t$, and by the Cauchy--Schwarz inequality and $\E b_{it}^4\le\E e_{it}^4\le C$ we have $\Var(W_1)\le C\sum_tC_{tt}^2$. The term $W_2$ is a quadratic form in the independent vectors $b_t$ with zero diagonal blocks. To apply Lemma~\href{https://www.dropbox.com/scl/fi/twffxpknlomlms08vsiw5/online_appendix.pdf?rlkey=rqwxqtyzb9bitv1swsa94n0ah&dl=0}{OA.2} in the Online Appendix, we need a bound on $\Cov(e)$. Since $\Cov(e)=\Cov(a)+\Cov(b)+\mathrm{diag}(\E q_{it}^2+\E\varepsilon_{it}^2)$, we have $\Cov(e)\succeq cI$ by Assumption~\ref{ass:dep}(a). Errors that share neither a unit nor a period are independent, so by Assumption~\ref{ass:dep}(a)--(b) every absolute row sum of $\Cov(e)$ is at most $\bar v=\sqrt C+2\rho$. Thus $cI\preceq\Cov(e)\preceq\bar vI$, and by the law of total covariance $\Cov(b)\preceq\Cov(e)$. By Lemma~\href{https://www.dropbox.com/scl/fi/twffxpknlomlms08vsiw5/online_appendix.pdf?rlkey=rqwxqtyzb9bitv1swsa94n0ah&dl=0}{OA.2} we have
\[
 \Var(W_2)\le2\bar v^2\sum_{t\ne s}\ \sum_{i\in N_t\cap N_s}\w_{it}^2\w_{is}^2\le2\bar v^2\sum_iB_{ii}^2 .
\]
Since $\Var(W)\le2\Var(W_1)+2\Var(W_2)$, inequality \eqref{eq:oracle-R1} becomes
\[
 \Var(R_1)\le K\Big(\sum_iB_{ii}^2+\sum_tC_{tt}^2\Big)+2\Var\big(\Var(S\mid\btau)\big).
\]
We may repeat the argument for $R_2$ with the roles of units and periods interchanged, conditioning on $\bnu$, and have the same bound with $\Var(\Var(S\mid\bnu))=\Var(V_{\bnu})$ in the last term.

In Step 2 we showed that $\Var(V_{\bnu})/V^2\to0$. Notice that Assumptions~\ref{ass:sources}--\ref{ass:weights-two way} are unchanged when the roles of units and periods are interchanged, because $\tr B=\tr C$, $\norm B_F=\norm C_F$, and $B$ and $C$ have the same largest eigenvalue. Thus, the same argument shows that $\Var(\Var(S\mid\btau))/V^2\to0$. Putting everything together, by $V\ge c\norm{\w}^2$ and $\sum_iB_{ii}^2+\sum_tC_{tt}^2\le2\norm B_F^2=2\norm{\w}^4/\eff(B)$ we have
\[
 \frac{\Var(\hat V_0)}{V^2}\le\frac{K}{\eff(B)}+\frac{6}{V^2}\Big\{\Var(V_{\bnu})+\Var\big(\Var(S\mid\btau)\big)\Big\}\longrightarrow0 .
\]

\end{proof}

\begin{proof}[Proof of Theorem~\ref{thm:main- two way}]
We start the proof in exactly the same way as the first three paragraph of the proof to Theorem~\ref{thm: one way cluster}. Namely, we fix $(it)$ and  by the same steps we arrive at $w=(w_{js})$ that have non- zero  entries only if $j=i$ or $s=t$ with the averaging restrictions $\sum_{j\in N_t}w_{jt}=0,$ $\sum_{s\in T_i}w_{is}=0.$ Our goal is to prove for all such vectors that $\|Mw\|^2\geq \frac59\|w\|^2$. By definition
\begin{align}
\norm{Mw}^2
=\min_{\alpha,\mu}\bigg[
&-(w_{it}-\alpha_i-\mu_t)^2
+\sum_{s\in T_i}(w_{is}-\alpha_i-\mu_s)^2 \notag\\
&+\sum_{j\in N_t}(w_{jt}-\alpha_j-\mu_t)^2
+\sum_{j\ne i}\sum_{s\in T_j\setminus\{t\}}
(\alpha_j+\mu_s)^2\bigg].
\label{eq:ls}
\end{align}
By writing down the FOCs for the optimization, we get
\begin{align}
\left\{\begin{array}{cc}
     \alpha_i=-\bar\mu(T_i);& \\
     \alpha_j=-\bar\mu(T_j)
+\frac{w_{jt}}{\abs{T_j}},& j\in N_t\setminus\{i\};\\
\alpha_j=-\bar\mu(T_j), & j\notin N_t;
\end{array}\right.~~~~~~~~~
\left\{\begin{array}{cc}
    \mu_t=-\bar\alpha(N_t); &  \\
   \mu_s=-\bar\alpha(N_s)
+\frac{w_{is}}{\abs{N_s}} , & s\in T_i\setminus\{t\};\\
\mu_s=-\bar\alpha(N_s), & s\notin T_i.
\end{array}\right.
\label{eq:ls}
\end{align}
Where $\bar\mu(S)=\frac{1}{|S|}\sum_{s\in S}\mu_s;~~ \bar\alpha(J)=\frac{1}{|J|}\sum_{j\in J}\alpha_j$. Thus, evaluating at optimizing $\alpha$ and $\mu$, 
\begin{align}
& \norm{Mw}^2=\;
\underbrace{(w_{it}-\alpha_i-\mu_t)^2}_{\text{term (I)}}
+\underbrace{\sum_{s\in T_i\setminus\{t\}}
(w_{is}+\bar\mu(T_i)-\mu_s)^2}_{\text{term (II)}} +\underbrace{\sum_{j\in N_t\setminus\{i\}}(w_{jt}-\alpha_j+\bar\alpha(N_t))^2}_{\text{term (III)}} \notag\\
&+{\underbrace{\frac12\sum_{j\ne i}
\sum_{s\in T_j\setminus\{t\}}
\left(\alpha_j+\mu_s\right)^2}_{\text{term (IV)}}
+\underbrace{\frac12\sum_{s\ne t}
\sum_{j\in N_s\setminus\{i\}}
\left(\alpha_j+\mu_s\right)^2}_{\text{term (V)}}} .
\label{eq:five-term-bound}
\end{align}
Define $\norm{w_i}^2 =\sum_{s\in T_i\setminus\{t\}}w_{is}^2, \norm{w_t}^2 =\sum_{j\in N_t\setminus\{i\}}w_{jt}^2.$ Then $\norm{w}^2=\norm{w_i}^2+\norm{w_t}^2+w_{it}^2.$ Also define $V(S)=\sum_{s\in S}\{\mu_s-\bar\mu(S)\}^2$ for a set of periods $S$ and $V(J)=\sum_{j\in J}\{\alpha_j-\bar\alpha(J)\}^2$ for a set of units $J$.

We further define the recentered terms $(w_i^\circ)_s=w_{is}+\frac{w_{it}}{\abs{T_i}-1},$ for $s\in T_i \setminus\{t\}$ and $(w_t^\circ)_j=w_{jt}+\frac{w_{it}}{\abs{N_t}-1}$ for $j\in N_t\setminus\{i\}$, so we have $\sum_{s\neq t} (w_i^\circ)_s=0$, $\sum_{j\neq i} (w_t^\circ)_j=0$, and
\[
\|w\|^2 = \|w_i^\circ\|^2+\|w_t^\circ\|^2+Kw_{it}^2,
\qquad
K=1+\frac1{\abs{T_i}-1}+\frac1{\abs{N_t}-1}.
\]
The FOCs imply  $\alpha_i+\mu_t=\mu_t-\bar\mu(T_i)
=\alpha_i-\bar\alpha(N_t)$. Therefore, for $s\ne t$ and $j\ne i$,
\begin{align*}
w_{is}+\bar\mu(T_i)-\mu_s
&=(w_i^\circ)_s
-\{\mu_s-\bar\mu(T_i\setminus\{t\})\}
+\frac{\alpha_i+\mu_t-w_{it}}{\abs{T_i}-1},\\
w_{jt}-\alpha_j+\bar\alpha(N_t)
&=(w_t^\circ)_j
-\{\alpha_j-\bar\alpha(N_t\setminus\{i\})\}
+\frac{\alpha_i+\mu_t-w_{it}}{\abs{N_t}-1}.
\end{align*}

In each line, the first two terms each sum to zero and the last term is constant in the summing index.  Consequently, terms (I)--(III) of \eqref{eq:five-term-bound} are exactly
\begin{align}
\sum_{s\in T_i\setminus\{t\}}
\left[(w_i^\circ)_s
-\{\mu_s-\bar\mu(T_i\setminus\{t\})\}\right]^2+
\sum_{j\in N_t\setminus\{i\}}
\left[(w_t^\circ)_j
-\{\alpha_j-\bar\alpha(N_t\setminus\{i\})\}\right]^2
+K(w_{it}-\alpha_i-\mu_t)^2.
\label{eq:recentered-decomposition}
\end{align}
Then we apply the Cauchy--Schwarz inequality to terms (II) and (III) and obtain
\begin{align}
&\sum_{s\in T_i\setminus\{t\}}
\left[(w_i^\circ)_s
-\{\mu_s-\bar\mu(T_i\setminus\{t\})\}\right]^2\ \ge\ \norm{w_i^\circ}^2
-2\norm{w_i^\circ}\sqrt{V(T_i\setminus\{t\})}
+V(T_i\setminus\{t\}),\label{eq:cauchy-bounds}\end{align}\begin{align}
    &\sum_{j\in N_t\setminus\{i\}}
\left[(w_t^\circ)_j
-\{\alpha_j-\bar\alpha(N_t\setminus\{i\})\}\right]^2\ \ge\ \norm{w_t^\circ}^2
-2\norm{w_t^\circ}\sqrt{V(N_t\setminus\{i\})}
+V(N_t\setminus\{i\}).
\end{align}
We now consider terms (IV) and (V). Define $G_j=(T_j\cap T_i)\setminus\{t\}$ and $H_s=(N_s\cap N_t)\setminus\{i\}\ \ (s\ne t)$, so that $G_j\subseteq T_j\setminus\{t\}$ and $H_s\subseteq N_s\setminus\{i\}$.
\begin{equation}\label{eq:row-rest}
\sum_{s\in T_j\setminus\{t\}}(\alpha_j+\mu_s)^2
\ \ge\ \sum_{s\in G_j}(\alpha_j+\mu_s)^2
= V(G_j)+\abs{G_j}\bigl(\bar\mu(G_j)+\alpha_j\bigr)^2 ,
\end{equation}
and symmetrically, for $s\ne t$, $\sum_{j\in N_s\setminus\{i\}}(\alpha_j+\mu_s)^2\ \ge\ V(H_s)+\abs{H_s}\bigl(\bar\alpha(H_s)+\mu_s\bigr)^2 .$ Define
\[
R_T=\sum_{j\ne i}V(G_j),~~
R_N=\sum_{s\ne t}V(H_s),~~
\Theta_T=\!\!\sum_{j\in N_t\setminus\{i\}}\!\!\abs{G_j}\bigl(\bar\mu(G_j)+\alpha_j\bigr)^2,~~
\Theta_N=\!\!\sum_{s\in T_i\setminus\{t\}}\!\!\abs{H_s}\bigl(\bar\alpha(H_s)+\mu_s\bigr)^2 ,
\]
so that, by \eqref{eq:five-term-bound} and \eqref{eq:row-rest},
\begin{equation}\label{eq:bulk-split}
\text{term (IV)}+\text{term (V)}\ \ge\
\tfrac12\bigl(R_T+\Theta_T\bigr)+\tfrac12\bigl(R_N+\Theta_N\bigr).
\end{equation}
Now we use Assumption~\ref{ass:two-design}, which implies $|G_j|\geq 3$, and obtain
\begin{align}
R_T=\sum_{j\ne i}V(G_j)
&=\sum_{j\ne i}\frac1{\abs{G_j}}
\sum_{\{s,z\}\subseteq G_j}(\mu_s-\mu_z)^2\notag\ge\frac{1}{\abs{T_i}-1}\sum_{j\ne i}\sum_{\{s,z\}\subseteq G_j}(\mu_s-\mu_z)^2
\\ & \ge\
\frac{3}{\abs{T_i}-1}
\sum_{\{s,z\}\subseteq T_i\setminus\{t\}}
(\mu_s-\mu_z)^2=3\,V(T_i\setminus\{t\}),
\label{eq:row-pair}
\end{align}
and symmetrically $R_N\ \ge\ 3\,V(N_t\setminus\{i\})$.
Define 
$\theta=\bar\mu(T_i\setminus\{t\})+\bar\alpha(N_t\setminus\{i\}),$
and we note that $\bar\mu(T_i)=-\alpha_i$ gives
$\bar\mu(T_i\setminus\{t\})=\frac{\abs{T_i}\bar\mu(T_i)-\mu_t}{\abs{T_i}-1}
=-\alpha_i-\frac{\alpha_i+\mu_t}{\abs{T_i}-1}$, and symmetrically
$\bar\alpha(N_t\setminus\{i\})=-\mu_t-\frac{\alpha_i+\mu_t}{\abs{N_t}-1}$ hence we have $\theta=-K\,(\alpha_i+\mu_t).$

Apply Cauchy--Schwarz to the
$\abs{N_t}-1$ summands and use $\abs{N_t}-1\ge 3$ by Assumption~\ref{ass:two-design}, 
\begin{align}
\Theta_T
&\ge 3\sum_{j\in N_t\setminus\{i\}}\bigl(\bar\mu(G_j)+\alpha_j\bigr)^2
\ \ge\ \frac{3}{\abs{N_t}-1}
\Bigl(\sum_{j\in N_t\setminus\{i\}}\bigl[\bar\mu(G_j)+\alpha_j\bigr]\Bigr)^2\notag\\
&= 3(\abs{N_t}-1)\bigl(\theta+\varepsilon_T\bigr)^2
\ \ge\ 9\bigl(\theta+\varepsilon_T\bigr)^2,
\label{eq:level-row}
\end{align}

\vspace{-0.2in}
where  $\varepsilon_T$ is
\[\begin{split}
\varepsilon_T
&:=\frac1{\abs{N_t}-1}\sum_{j\in N_t\setminus\{i\}}\bigl[\bar\mu(G_j)+\alpha_j\bigr]-\underbrace{\big(\bar\mu(T_i\setminus\{t\})+\bar\alpha(N_t\setminus\{i\})\big)}_{\theta}\\
&=\frac1{\abs{N_t}-1}\sum_{j\in N_t\setminus\{i\}}\bar\mu(G_j)-\bar\mu(T_i\setminus\{t\})
+\underbrace{\frac1{\abs{N_t}-1}\sum_{j\in N_t\setminus\{i\}}\alpha_j-\bar\alpha(N_t\setminus\{i\})}_{=0}\\
&=\frac1{\abs{N_t}-1}\sum_{j\in N_t\setminus\{i\}}
\bigl\{\bar\mu(G_j)-\bar\mu(T_i\setminus\{t\})\bigr\},
\end{split}\]

For $j\in N_t\setminus\{i\}$ we have $G_j\subseteq T_i\setminus\{t\}$ and $\abs{G_j}\ge 3$. Hence
\begin{equation}\label{eq:subset-mean}
\bigl\{\bar\mu(G_j)-\bar\mu(T_i\setminus\{t\})\bigr\}^2
\le\frac1{\abs{G_j}}\sum_{s\in G_j}\{\mu_s-\bar\mu(T_i\setminus\{t\})\}^2
\le\frac{V(T_i\setminus\{t\})}{3} .
\end{equation}
Now we apply the inequality $(u+v)^2\ge(1-\lambda)u^2-\Bigl(\frac1\lambda-1\Bigr)v^2 $ for $\lambda=\frac67$ and obtain

\begin{equation}\label{eq:level}
\Theta_T\ge \frac97\theta^2-\frac36V(T_i\setminus\{t\}),
\quad
\Theta_N \ge \frac97\,\theta^2-\frac36V(N_t\setminus\{i\}) .
\end{equation}Then combining Inequality \eqref{eq:bulk-split}, \eqref{eq:row-pair}, and \eqref{eq:level}, we have 
\begin{equation}\label{eq:bulk-joint}
\text{(IV)}+\text{(V)}
\ \ge\frac54 V(T_i\setminus\{t\})
+\frac54V(N_t\setminus\{i\})
+\frac97\theta^2\ge\ \frac54\Big(V(T_i\setminus\{t\})+V(N_t\setminus\{i\})+K(\alpha_i+\mu_t)^2\Big) .
\end{equation}
Now we put everything together. By \eqref{eq:five-term-bound},
\eqref{eq:recentered-decomposition}, \eqref{eq:cauchy-bounds} and
the last inequality, we have
\begin{align}
\norm{Mw}^2\ge{}&
\norm{w_i^\circ}^2
-2\norm{w_i^\circ}\sqrt{V(T_i\setminus\{t\})}+\frac94\,V(T_i\setminus\{t\})\notag\\
&+\norm{w_t^\circ}^2
-2\norm{w_t^\circ}\sqrt{V(N_t\setminus\{i\})}+\frac94\,V(N_t\setminus\{i\})\notag\\
&+K(w_{it}-\alpha_i-\mu_t)^2+\frac54 K(\alpha_i+\mu_t)^2,
\label{eq:checkpoint}
\end{align}

\vspace{-0.2in}
Completing the squares 
\[\begin{split}
&\norm{w_i^\circ}^2-2\norm{w_i^\circ}\sqrt{V(T_i\setminus\{t\})}+\frac94\,V(T_i\setminus\{t\})\\
&\qquad=\Bigl(\sqrt{\frac94\,V(T_i\setminus\{t\})}-\frac{\norm{w_i^\circ}}{\sqrt{9/4}}\Bigr)^2
+\Bigl(1-\frac49\Bigr)\norm{w_i^\circ}^2
\ \ge\ \frac59\norm{w_i^\circ}^2 ,
\end{split}\]
and likewise for the second line.  Apply 
$K(w_{it}-e)^2+zK e^2\ge\frac{z}{1+z}Kw_{it}^2$ with $z>0$ to the third line with $z=\frac54$ and we get 
\[
K(w_{it}-\alpha_i-\mu_t)^2+\frac54 K(\alpha_i+\mu_t)^2
\ \ge\ \frac59\,K\,w_{it}^2 .
\]
Substituting into \eqref{eq:checkpoint} and using
$\norm w^2=\norm{w_i^\circ}^2+\norm{w_t^\circ}^2+Kw_{it}^2$,
\begin{align}
\norm{Mw}^2\ \ge\;&
\frac59\norm{w_i^\circ}^2
+\frac59\norm{w_t^\circ}^2
+\frac59K w_{it}^2\ \ge\ \frac59\,\|w\|^2.
\label{eq:one-column-bound}
\end{align}
Inequality \eqref{eq:one-column-bound} holds for every column of
$X$. Summing it over the columns, and then applying the mirrored argument to every row, gives $\norm{MX}_F^2\ge \frac59 \norm X_F^2,$
and $\norm{XM}_F^2\ge \frac59 \norm X_F^2.$
\begin{equation}\label{eq:aggregate}
x'Gx=\norm{MXM}_F^2
\ge\norm{MX}_F^2+\norm{XM}_F^2-\norm X_F^2
\ge(2\frac59-1)\norm X_F^2=\frac19\norm X_F^2.
\end{equation}
\end{proof}

\end{document}